# Disorder-Driven Conduction and Negative Thermoresistive Behaviour of Manganese-Substituted Brownmillerite: Structural, Topographical, Electrical and Optical Properties

D. Panda[a], S.S. Hota[b], Nguyen Duc Toan[c], Yunsang Lee[c], Naohisa Takesue[d], Sang Don Bu[a,e*]

[a]Department of Physics, Jeonbuk National University, Jeonju, 54896, Republic of Korea

[b]Dept. of Physics, SOA (DU), Bhubaneswar-751030, India

[c]Department of Physics and Integrative Institute of Basic Sciences, Soongsil University, Seoul, 06978, South Korea

[d]Department of Applied Physics, Fukuoka University, Fukuoka, 814-0180, Japan

[e]Research Institute for Materials and Energy Sciences, Jeonbuk National University, Jeonju, 54896, Republic of Korea

[*]Corresponding Author: **sbu@jbnu.ac.kr**

## Abstract

A manganese-substituted brownmillerite (Mn-KBFO) was designed to tune its electrical conduction and optical response. Preliminary analysis of the X-ray diffraction pattern by Le Bail fitting, together with N-TREOR09 indexing (a trial-and-error approach), indicates a monoclinic structure with lattice parameters a = 7.85 Å, b = 5.94 Å, c = 5.59 Å and β = 94.43°. Three-dimensional scanning electron microscopy shows an anisotropic surface morphology with an average grain size of about 4.8 μm, and surface roughness was quantified using the ISO25178 areal topography parameters. Dielectric, impedance and conductivity spectra recorded between 1 kHz and 1 MHz over 25–500 °C were used to study Maxwell–Wagner dispersion, relaxation behaviour and charge transport. From these data, the activation energy ($E_a$), the density of localized states at the Fermi level ($N_F$) and the characteristic temperature ($T_F$) were extracted at each temperature, with $T_F$ serving as a measure of structural disorder. The average number of charges (ANC) falls as temperature rises. This points to fewer trapped charge carriers and suggests that additional conduction mechanisms become active. The temperature coefficient of resistance (TCR), sensitivity factor ($\alpha$), stability factor ($S_f$) and thermistor constant ($\beta$) together show that Mn-KBFO is a strong candidate for negative temperature coefficient (NTC) thermistors. In addition, Mn substitution produces a dual optical band gap, which makes the material promising for next-generation optoelectronic sensors.

## 1. Introduction

Temperature sensors are widely used in homes, industry, labs, and medicinal manufacturing machines. Commercial options include thermocouples, resistance thermometers, and semiconductive ceramics with negative temperature coefficient resistances (NTCR). NTCR ceramic sensors are popular for offering high sensitivity and accuracy at low cost [1]. Dielectric capacitors offer superior power density and longevity [2-4]. Energy-storage ceramics—linear dielectrics, ferroelectrics, antiferroelectrics, and relaxors—are widely used in high-voltage charging systems for their power density, thermal tolerance, and affordability [5-7].

Researchers use a variety of dopants to increase oxide conductivity, frequently by generating oxygen vacancies. The physical properties of transition metal oxides are strongly influenced by their oxygen content. Small variations in oxygen content alter the valence of the transition metal, which, in turn, affects behaviours such as superconductivity, magnetism, ferroelectricity, ionic conduction, and catalytic activity. Mixed-valence TMOs are of interest for oxygen-separation membranes, electronics, battery and fuel cell cathodes, hydrogen generation via water splitting, and catalysts [8-11].

In brownmillerite-type $Sr_2Fe_2O_{5+\delta}$ material, iron-based hyperstoichiometric oxygen inclusion amplified the p-type conductivity and created impurity-type acceptor levels [12]. For photovoltaic, magnetoelectric, and electronic device applications, the brownmillerite $KBiFe_2O_5$ (KBFO) has attracted significant interest [13–15]. Band structure, carrier concentration, magnetic ordering, and polarisation may all be adjusted by adding ionic dopants like Co, Ru, and La, which alter the crystal chemistry and charge balance. It has been demonstrated that these dopants enhance the multifunctional properties of KBFO [16], including improving electrical conductivity and dielectric behaviour for electronics, increasing magnetoelectric coupling for spintronic or sensing applications, and enhancing light absorption and charge separation for photovoltaics.

In comparison to pure KBFO thin films (Pr = 1.45 μC $cm^{-2}$), Jalaja and Dutta [18] found a 2.5-fold increase in remanent polarisation for KBFO–PVA composite films (Pr = 3.7 μC $cm^{-2}$). Ferroelectric, transport, and photoelectric responses are enhanced by a pressure-induced polarisation phase, according to Zhang et al [19]. In a separate study, Zhang et al. examined the effects of calcination temperature on solid-state-synthesised KBFO and proposed an optimal range of 1023–1073 K [20]. Zhai et al. prepared KBFO thin films on quartz by chemical deposition and found that 750 °C was a suitable annealing temperature for improved film properties [21].

Rai and Molli investigated the effects of several chelating agents on KBFO nanoparticles made using sol-gel synthesis [22]. When tartaric acid was used instead of citric acid, maleic acid, or sucrose, KBFO with better physical characteristics became available. In comparison with undoped KBFO, the same group also reported higher magnetisation for KBFO doped with 15 mol% La [23] and 15 mol% Y [24].

Melo et al. [17] prepared the nanofibers of KBFO by electrospinning, which exhibited a paramagnetism of 0.23 emu g–1 at 10 kOe, along with a 1.72 eV optical band gap. Unlike orthorhombic KBFO, monoclinic KBFO is stable at high temperatures, which is a crucial characteristic for many applications [25].

Since manganese (Mn) substitution significantly reduces leakage current in bismuth ferrite (BFO) while creating a limited residual magnetisation, it is particularly appealing. Furthermore, Mn can alter defect chemistry and local electronic structure, which may enhance magnetic coupling and device reliability while also stabilising dipole ordering [26].

This study examines the narrow optical band gap, electronic relaxation behaviour, and the mechanisms that govern charge transport mechanisms. Frequency- and temperature-dependent AC conductivity was interpreted using three established models: overlapping large polaron tunnelling (OLPT), quantum mechanical tunnelling (QMT), and correlated barrier hopping (CBH). Each describes a different way charge carriers move between localized sites. The DC conduction was further analysed within the Mott variable-range hopping (Mott-VRH) framework, in which carriers hop between localized states near the Fermi level. This approach gives insight into the density of those states and the degree of disorder in the lattice. Together, these findings link the electronic structure to its functional performance of the material. It’s stable negative temperature coefficient of resistance at elevated temperatures makes it a strong candidate for high-temperature NTC thermistors and the narrow band gap directed to promising applications in next-generation optoelectronic devices.

## 2. Preparation and characterization

### 2.1 Essential materials

Conventional solid-state sintering was used to create the Mn-doped KBFO ceramic. A METTLER TOLEDO digital balance was used to accurately weigh the raw ingredients, which included $K_2CO_3$ (CDH, 99%), $Bi_2O_3$ (HIMEDIA, 99%), $Fe_2O_3$ (LOBA CHEMIE, 99%), and $Mn_2O_3$ (OTTO CHEMIE, 95%). After calculating stoichiometric proportions, the relevant reaction equation is determined.

$$½\ K_2CO_3 + ½\ Bi_2O_3 + 0.95Fe_2O_3 + 0.05Mn_2O_3 \rightarrow KBiFe_{1.9}Mn_{0.1}O_5 + ½CO_2\uparrow \quad (1)$$

## 2.2 Synthesis process

The weighed powders were thoroughly ground for six hours in air using an agate mortar and pestle to ensure uniform mixing. The homogenised powder was then calcined in a muffle furnace at 800 °C for 5 hours, a temperature well below the material’s sintering point. For pellet preparation, 1–1.5 g of the PVA-added powder was compacted in a KBr hydraulic press (12 mm die) under 5 tons for 10 minutes to produce ~2 mm-thick pellets. Finally, the pellets are sintered at 830 °C for 4 hours to improve densification and mechanical strength.

## 2.3 Material characterizations

At room temperature, X-ray powder diffraction (Rigaku Ultima IV, $\lambda$ = 1.5405 Å) was carried out across $2\theta$ = 20–80°. SEM-EDX (ZEISS) at 20 kV was used to analyse microstructure and composition. High-purity silver paint was applied to sintered pellets, which were then cured for three hours at 100°C. An LCR meter (N4L PSM 1735) was used to conduct electrical tests at temperatures between 25 and 500°C and frequencies between 1 kHz and 1 MHz. The diffuse reflectance spectra was investigated using a UV spectrophotometer (JASCO V-670). The preparation and characterisation of the Mn-KBFO sample are shown in Fig1.

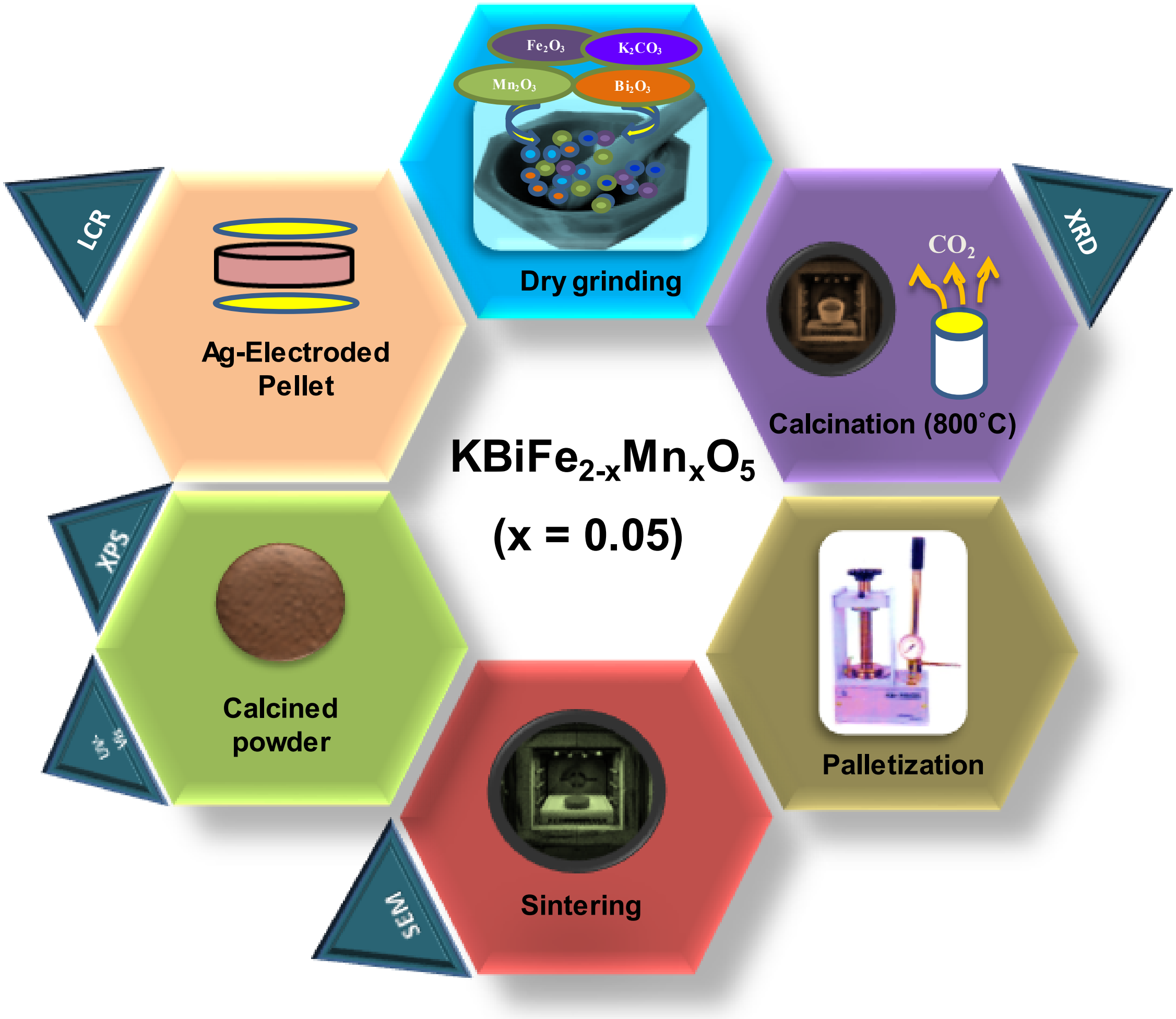

Fig.1 Schmatic diagram of preparation and charecterization of Mn-KBFO sample.

## 3. Discussion of results

### 3.1 Structural study

Room-temperature XRD of calcined Mn-KBFO powder (Fig. 2a) was used to determine the symmetry and unit-cell parameters. The phase analysis was performed using EXPO software [27, 28].

Determining the correct crystal structure from limited powder diffraction data is challenging, since accurate symmetry assignment, lattice constants, Miller indices, and other structural parameters require robust analysis. We employed the N-TREOR09 [29] routine within EXPO 2014 for phase identification, obtaining Miller indices and associated standard deviations.

Initial unit-cell parameters were refined using the least-squares program PIRUM (Werner, 1969), and the reliability of the results was assessed via the Smith and Snyder (1979) standard-deviation criterion. Following phase identification, Le Bail and Rietveld-style fitting in EXPO were performed to refine the lattice parameters further and produce a probable atomic pair distribution function (PDF), shown in Fig. 2(b).

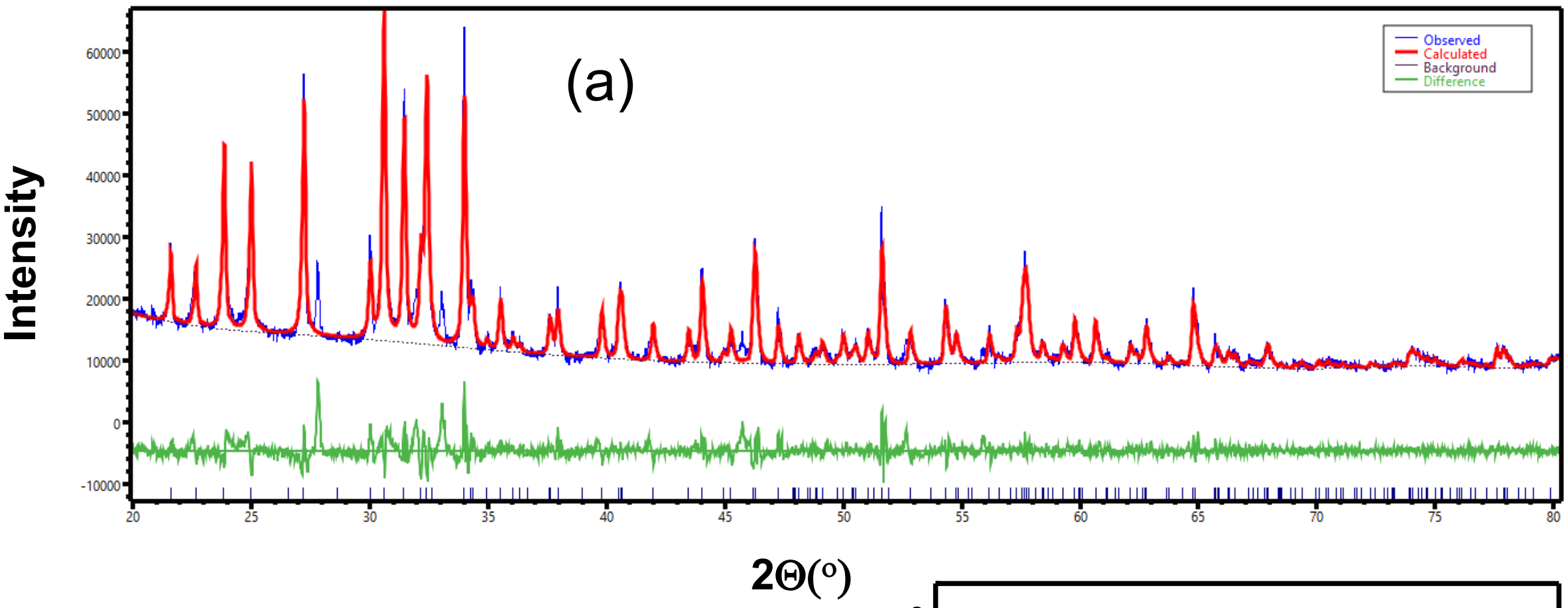

**Table-1**

| Cell Parameters | R- Factors |
|---|---|
| a = 7.85 Å,<br>b = 5.94 Å,<br>c = 5.69 Å,<br>$\beta$ = 94.43°<br>Cell volume: 265.32 $(Å)^3$ | $R_p$ = 5.08%,<br>$R_{wp}$ = 6.49%<br><br>(Background modelled by a Chebyshev polynomial) |

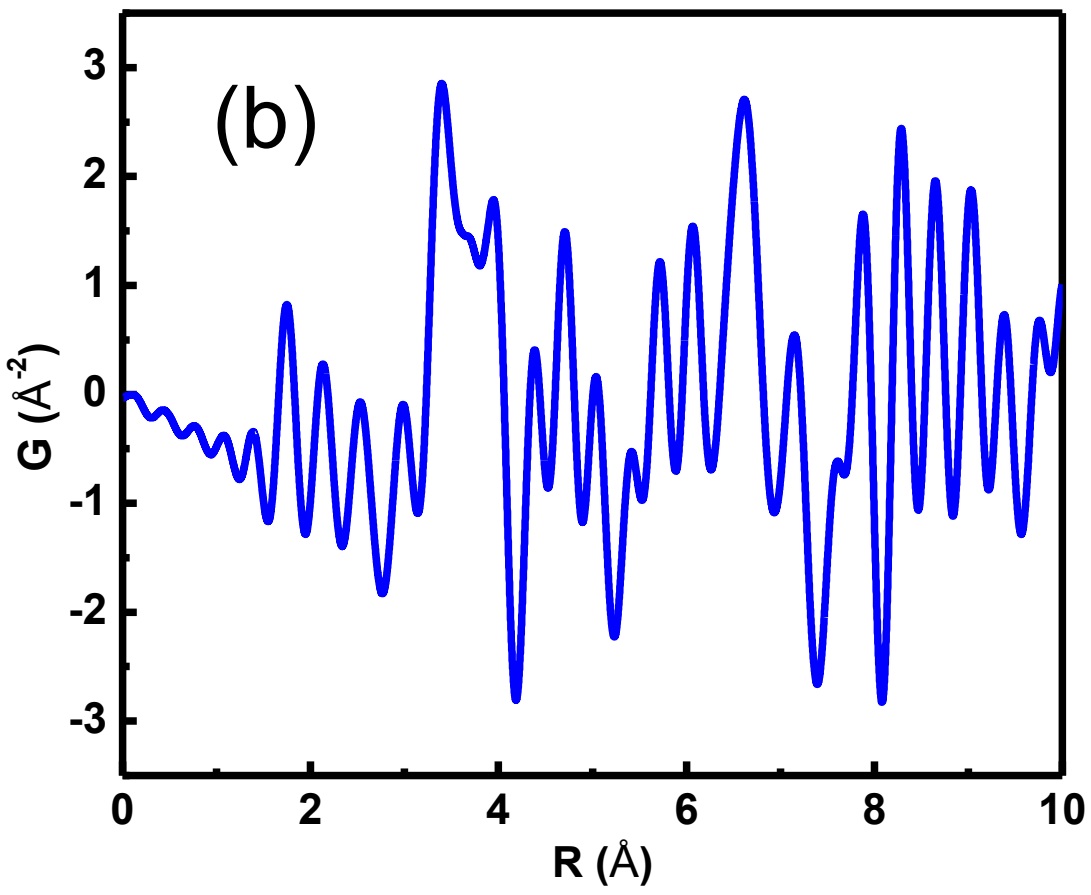

Fig. 2 (a) Refined XRD pattern, and (b) pair distribution function (PDF) pattern of Mn-KBFO material.

Figure 2(a) displays the refined XRD pattern of Mn-KBFO after Le Bail fitting. The structure refines to monoclinic with a = 7.85 Å, b = 5.94 Å, c = 5.69 Å, β = 94.43°. Refinement details are listed in Table 1. Rp and Rwp are the profile and weighted-profile residuals; the background was modelled using a Chebyshev polynomial [30]. In similar manner, already the phase of brownmillerite is refined in Reitveld refinment and there is so many works confirms the presesnce of the monoclinic phase as similar results by seen in Le Bail refinment [22-24].

The pair distribution function (PDF) in Fig. 2(b) provides qualitative local structural information, expressed as G(r). The PDF G(r) [31] is defined as:

$$G(r) = \frac{2}{\pi} \int_0^{\infty} F(Q) \, \sin(Qr) \, dQ$$

$$= \frac{2}{\pi} \int_0^{\infty} Q[S(Q) - 1] \, \sin(Qr) \, dQ \qquad (2)$$

$F(Q) = Q[S(Q) - 1]$, Here $F(Q)$ is reduced total scattering function and S(Q), r & Q, represents the structure-function, distance in real space of the symmetry, & momentum transfer of X-rays, respectively. G(r), obtained by Fourier transforming powder diffraction data and corrected for absorption, multiple scattering, and inelastic effects, maps local atomic structure. Peak positions give interatomic distances within the monoclinic lattice; peak areas indicate pair abundance (weighted by scattering strength); widths measure disorder (thermal or structural); the maximum distance peak denotes the coherent domain size of the material [32].

## 3.2 Surface studies

Fig. 3(a) SEM shows uniformly distributed, variably sized and shaped grains indicative of a polycrystalline material. Grain sizes were measured with ImageJ. Fig. 3(b) plots grain-size distribution (x: grain size (μm), y: counts (%)). The histogram yields an average grain size of 4.8 μm (1).

This topological studies inducing for observe the surface nature. Its only giving the qualitative analysis for the prepared sample. Theses informations are mostly necessary for the surface texture research in simillar materials for other researchers. The 3-dimensional (3D) SEM image is shown in Fig. 3.1 (a). That clearly indicates different grain heights in the proposed material. For better visibility, the topographic grains with well-defined grain boundaries are shown in Fig. 3.1(b). The figure clearly distinguishes the highly intense grains (marked in white and red) from the low-intensity grains (marked in blue) across the material surface.

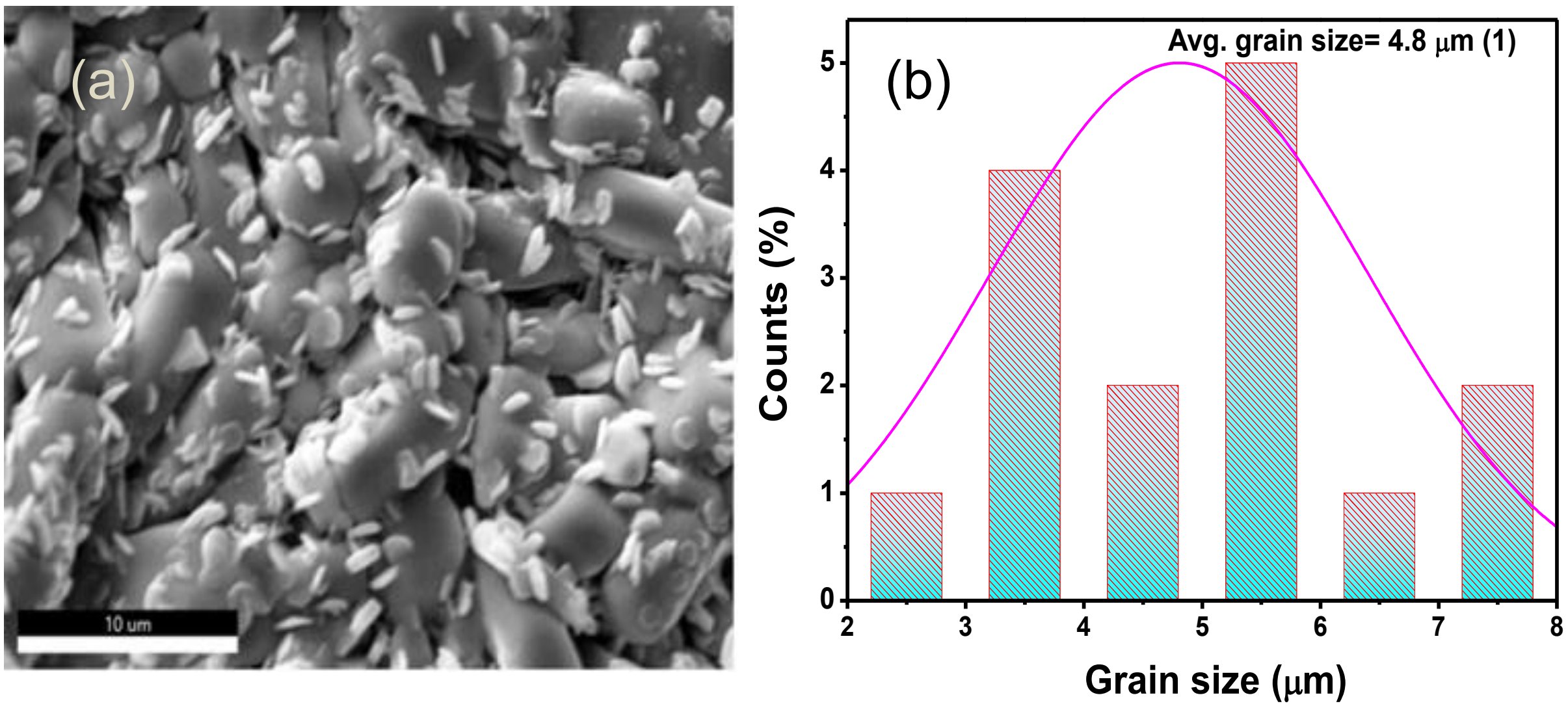

Fig. 3 (a) SEM image, and (b) grain size distribution curve of Mn-KBFO material.

The fractal characterisation of the sample surface is shown in Fig. 3.1(c). Finding the smooth-to-rough crossover (SRC), which marks the length scale at which surface behaviour shifts from smooth to rough, is crucial for applications that require friction and contact mechanics. The fractal dimension, Dls, measures the geometric complexity of the surface beyond standard Euclidean descriptions and is calculated from the linear area of the displayed data. Fractal complexity, or Lsfc, provides a single measure of surface irregularity by expressing how much more complicated the surface topology is as compared to a flat plane (or a one-dimensional profile). Smfc marks the length scale at which surface complexity is highest, aiding correlations with properties such as wear, adhesion, and wettability. $R^2$ measures fit quality; higher values indicate more reliable fractal descriptors for performance comparisons.

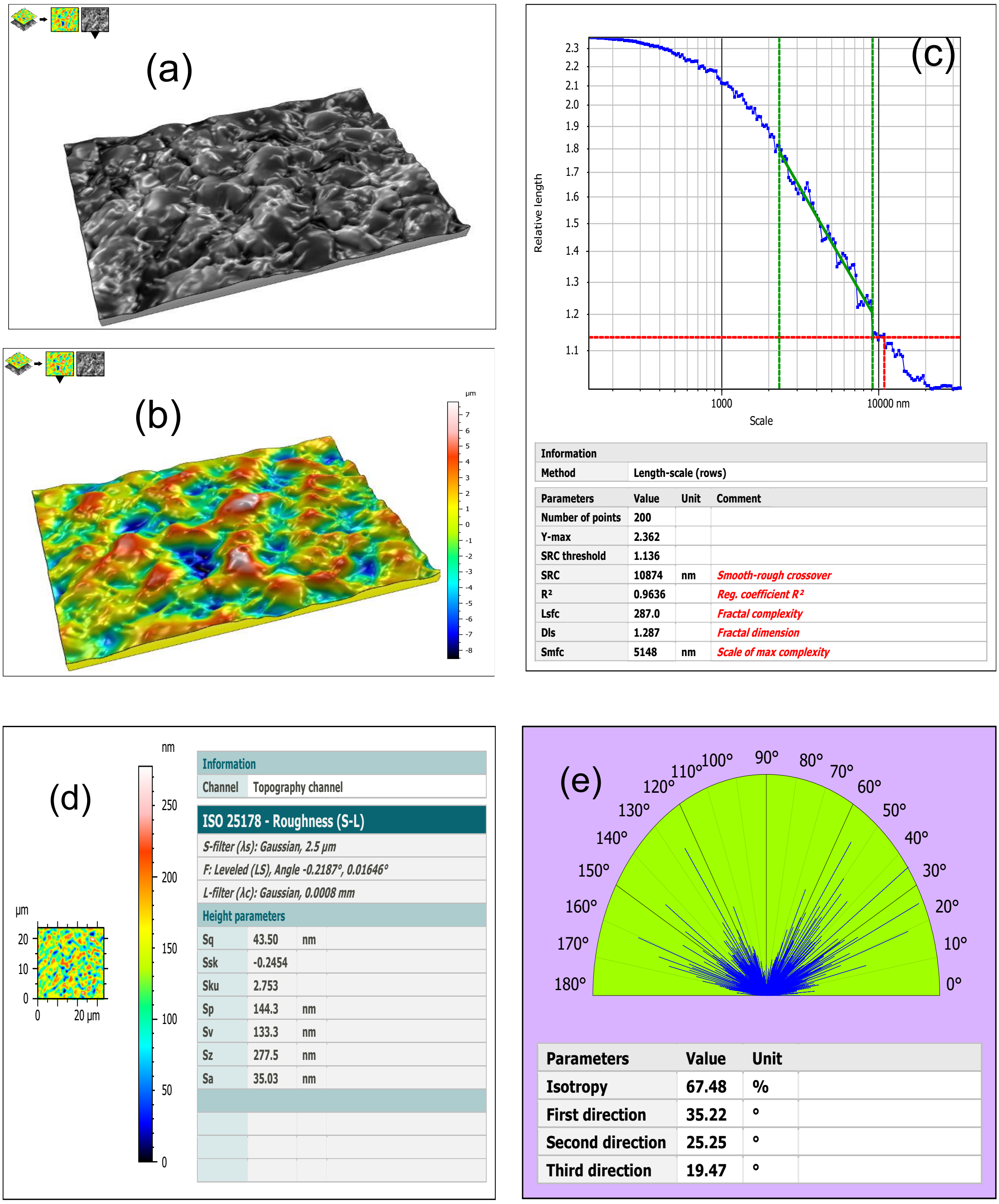

| Information | |
| --- | --- |
| Method | Length-scale (rows) |

| Parameters | Value | Unit | Comment |
| --- | --- | --- | --- |
| Number of points | 200 | | |
| Y-max | 2.362 | | |
| SRC threshold | 1.136 | | |
| SRC | 10874 | nm | *Smooth-rough crossover* |
| $R^2$ | 0.9636 | | *Reg. coefficient $R^2$* |
| Lsfc | 287.0 | | *Fractal complexity* |
| Dls | 1.287 | | *Fractal dimension* |
| Smfc | 5148 | nm | *Scale of max complexity* |

| Information | |
| --- | --- |
| Channel | Topography channel |

| ISO 25178 - Roughness (S-L) | | | |
| --- | --- | --- | --- |
| *S-filter (λs): Gaussian, 2.5 µm* | | | |
| *F: Leveled (LS), Angle -0.2187°, 0.01646°* | | | |
| *L-filter (λc): Gaussian, 0.0008 mm* | | | |
| Height parameters | | | |
| Sq | 43.50 | nm | |
| Ssk | -0.2454 | | |
| Sku | 2.753 | | |
| Sp | 144.3 | nm | |
| Sv | 133.3 | nm | |
| Sz | 277.5 | nm | |
| Sa | 35.03 | nm | |

| Parameters | Value | Unit | |
| --- | --- | --- | --- |
| Isotropy | 67.48 | % | |
| First direction | 35.22 | ° | |
| Second direction | 25.25 | ° | |
| Third direction | 19.47 | ° | |

Fig. 3.1 (a) 3D SEM image, (b) 3D Topographic image, (c) fractal study, (d) roughness in ISO 25178, and (e) polar curve of Mn-KBFO material.

Regression coefficient $R^2$ is 0.963, SRC is 10874 nm, Smfc is 5148 nm, and complexity (Lsfc) and fractal dimension (Dls) are 287 and 1.287, respectively. Fig. 3.1 (d) displays the topographic roughness of the material’s surface. By looking at the visible grains and voids on the surface, the surface roughness is evaluated with the topographical ISO standard 25178 [33].

The following operators and mathematical explanations were used to specify the surface texture properties:

$$S_q = \sqrt{\frac{1}{A}\iint_A Z^2(x,y)dx.dy}, S_{sk} = \frac{1}{{S_q}^3}\left[\frac{1}{A}\iint_A Z^3(x,y)dx.dy\right], \; S_a = \frac{1}{A}\iint_A |Z(x,y)|dx.dy \qquad (3)$$

Here, Sq is the surface RMS height; Sp is the peak maximum. Sku and Ssk are the height distribution kurtosis and skewness. Sv, Sz, and Sa denote maximum depth, overall peak-to-base height, and mean arithmetic height, respectively.

Fig. 3.1(e) presents a polar plot of texture orientations. Isotropy denotes uniform properties in all directions; here, an isotropy value of 67.48% indicates the surface shows noticeable directional dependence, i.e., partial anisotropy. All the topographic analysis is performed by DigitalSurf software [34].

## 3.3 Analysis of X-ray Photoelectron Spectroscopy

To evaluate the electronic state configuration of the constituent elements K, Bi, Fe, Mn, and O, X-ray Photoelectron Spectroscopy (XPS) is carried out for the preapared material. Fig. 3.1.2 (a) shows the full binding energy (BE) spectrum of the material. Here all the constituent elements of are clearly visible.

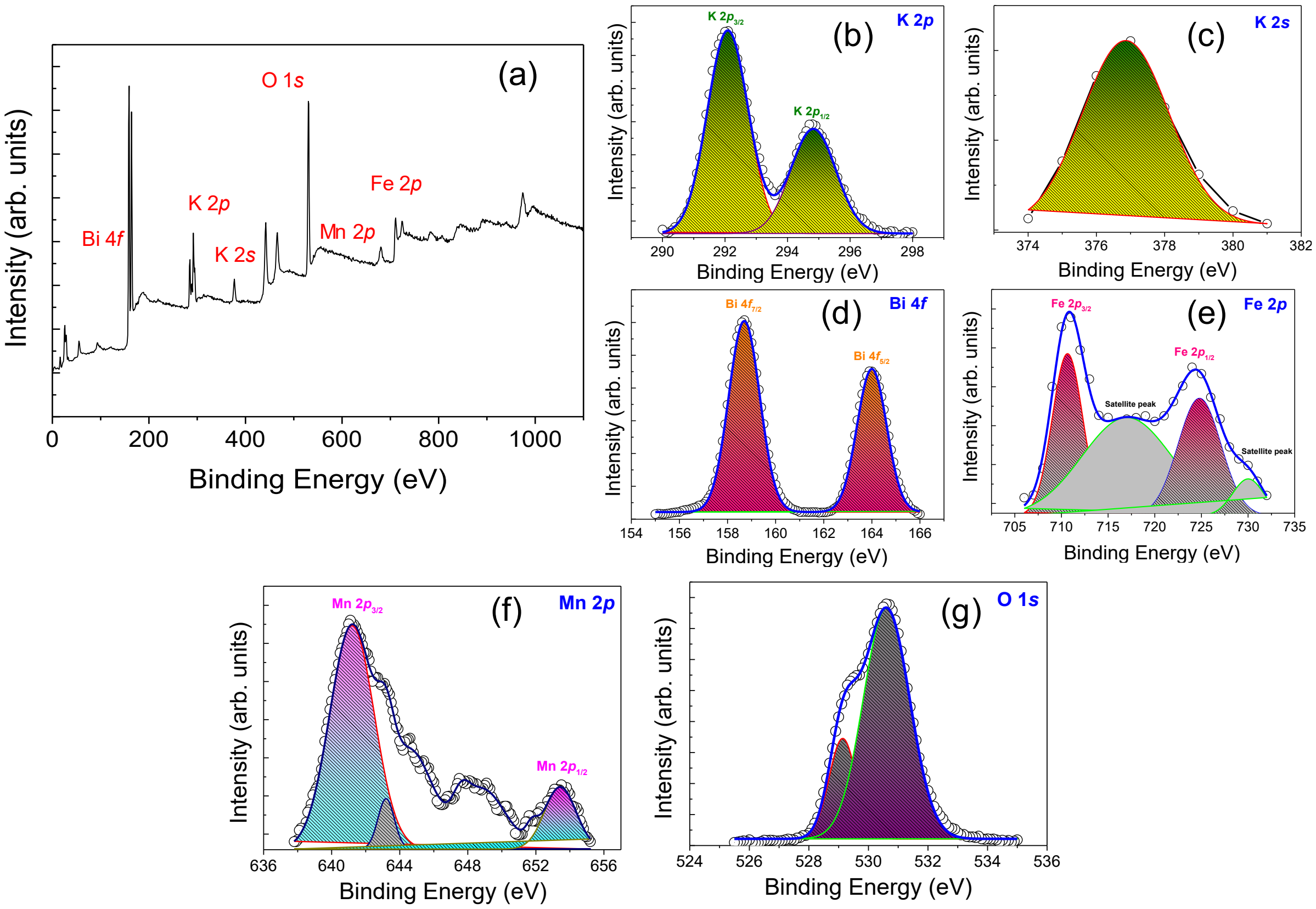

Fig. 3.1.2 (a) Full XPS spectra , XPS spectra of (b) K 2*p*, (c) K 2*s*, (d) Bi 4*f*, (e) Fe 2*p*, (f) Mn 2*p*, and (g) O 1*s* of Mn-KBFO material.

In Fig. Fig. 3.1.2 (b) and (c) the XPS spectra peaks of K 2*p* and K 2*s* are lies between 292.08 ± 0.005 eV (K $2p_{3/2}$) , 294.82 ± 0.01 eV(K $2p_{1/2}$) and 376.85 ± 0.04 eV respectively [35, 36]. The presence of $K^+$ ionic charge is verified in the material. As it is seen that the BE of the K+ ion is slightly reduced from 2.8 to 2.74 eV in Mn-KBFO [36]. XPS spectra corresponding to Bi 4*f* for Mn-KBFO split into two spin orbit peaks (Fig. 3.1.2 (d)) occurring at 158.69 ± 0.002 eV (Bi $4f_{7/2}$) , 164 ± 0.003 eV (Bi $4f_{5/2}$) confirming the presence of $Bi^{3+}$ ion [37]. Fig. 3.1.2 (e) and (f) shows the presensence of $Fe^{3+}$ and $Mn^{3+}$ charge configuration. It is clearly seen that the presence of Fe $2p_{3/2}$ (710.65 ± 0.07 eV) and Fe $2p_{1/2}$ (724.79 ± 0.30 eV) with two conjuction of satellite peaks confirming the $Fe^{3+}$ ion with the BE of 14.14 eV [37]. On the other hand, Manganease having spin orbits Mn $2p_{3/2}$ (641.1 ± 0.03 eV) and Mn $2p_{1/2}$ (653.4 ± 0.03 eV) confirming the $Mn^{3+}$ charge orientation [38, 39]. Another conjugate peak of the Mn is seen in $Mn^{2+}$ $2p_{3/2}$ at 643.19 ± 0.03 eV [40]corresponds to $Mn^{2+}$ that is some minor impurity phase as also seen in XRD. The O 1*s* of Fig. 3.1.2 (g) demonstrates folded peaks at 529.13 and 530.6 eV, attributed to mettalic oxygen bond and absorbed surface oxygen classes respectively [41]. All of the XPS analysis confirms the balanced charge formation of Mn-KBFO material.

## 3.4 Analysis of UV-vis Spectroscopy

The UV-vis absorbance spectrum of Mn-KBFO is analysed within the room temperature. The absorbance with clearly visible region is seen in 400-700 nm wavelength as depicted in Fig. 3.1.3 (a). According to the Kubelka–Munk and Wood–Tauc [42] for diffuse reflectance,

$$[F(R) \times h\upsilon]^2 = A(h\upsilon - E_g) \tag{3.1}$$

Where, ‘h’ is the Planks constant, $\upsilon$ is frequency, F(R) is the Kubelka–Munk function, R and A are reflectance and the proportionality constant respectively.

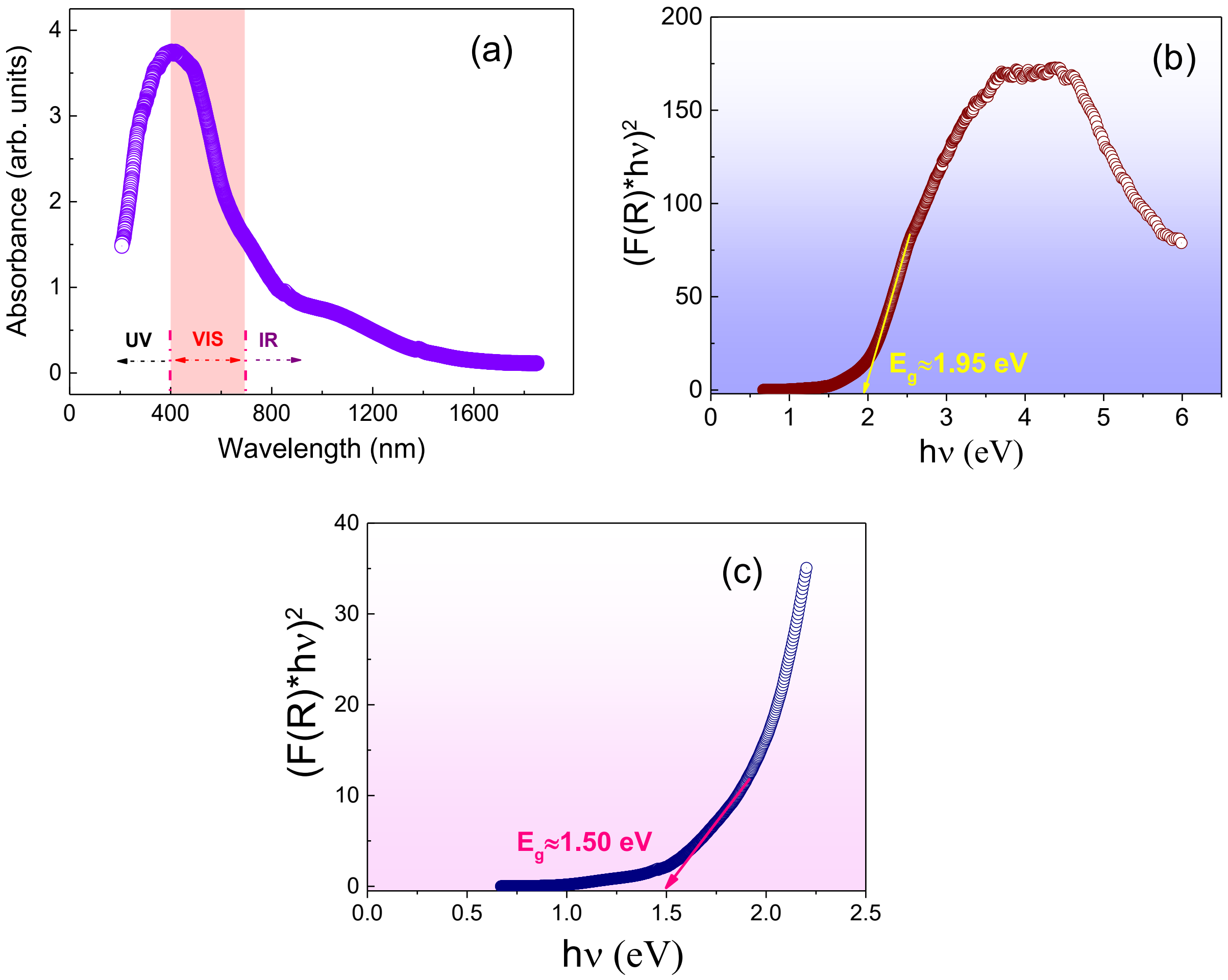

Fig. 3.1.3 (a) Absorbance w.r.t wavelength, Optical energy band of (b) visible range and (c) near infrared range of Mn-KBFO material.

From the Fig. 3.1.3 (b), the optical $E_g$ of the Mn-KBFO is nearly equal to be 1.95eV. This is lies between the visible region. Interstingly near infrared region another bandgap is clearly identified that is depicted in Fig. 3.1.3 (c). A recent investigation of Su et al. reported the dual bandgap of brownmillerite KBFO [43]. That novelity of the KBFO is also seen in Mn-KBFO material. The $E_g$ near infrared is nearly equal to 1.5 eV. As the Brownmillerite KBFO has lower $E_g$ ranging from 1.6 – 2 eV [35, 43]. It has been clearly observed that the $Mn^{3+}$ ~ $Mn^{2+}$ switching orbit ionic change create the lowering $E_g$ for the proposed material. The Mn-KBFO is also suitable for the next generation optoelectronic and photovoltaic applications.

## 3.5 Studies of dielectric property

Figs. 4(a) and 4(b) show how relative permittivity ($\varepsilon_r$) and loss tangent ($\tan\delta$) vary with frequency and temperature. Dielectric constants typically decrease with increasing frequency because low-frequency regions support multiple polarisation mechanisms, whereas electronic polarisation dominates at high frequencies [44, 45]. Maxwell interprets the observed decline in εr and tanδ–Wagner two-layer models and Koop’s theory [46], which treat the material as conductive grains separated by resistive grain boundaries. At low frequencies, charge accumulation at grain boundaries is significant, requiring more energy to mobilise carriers due to their high resistance; at higher frequencies, grains respond more readily, reducing overall dielectric response.

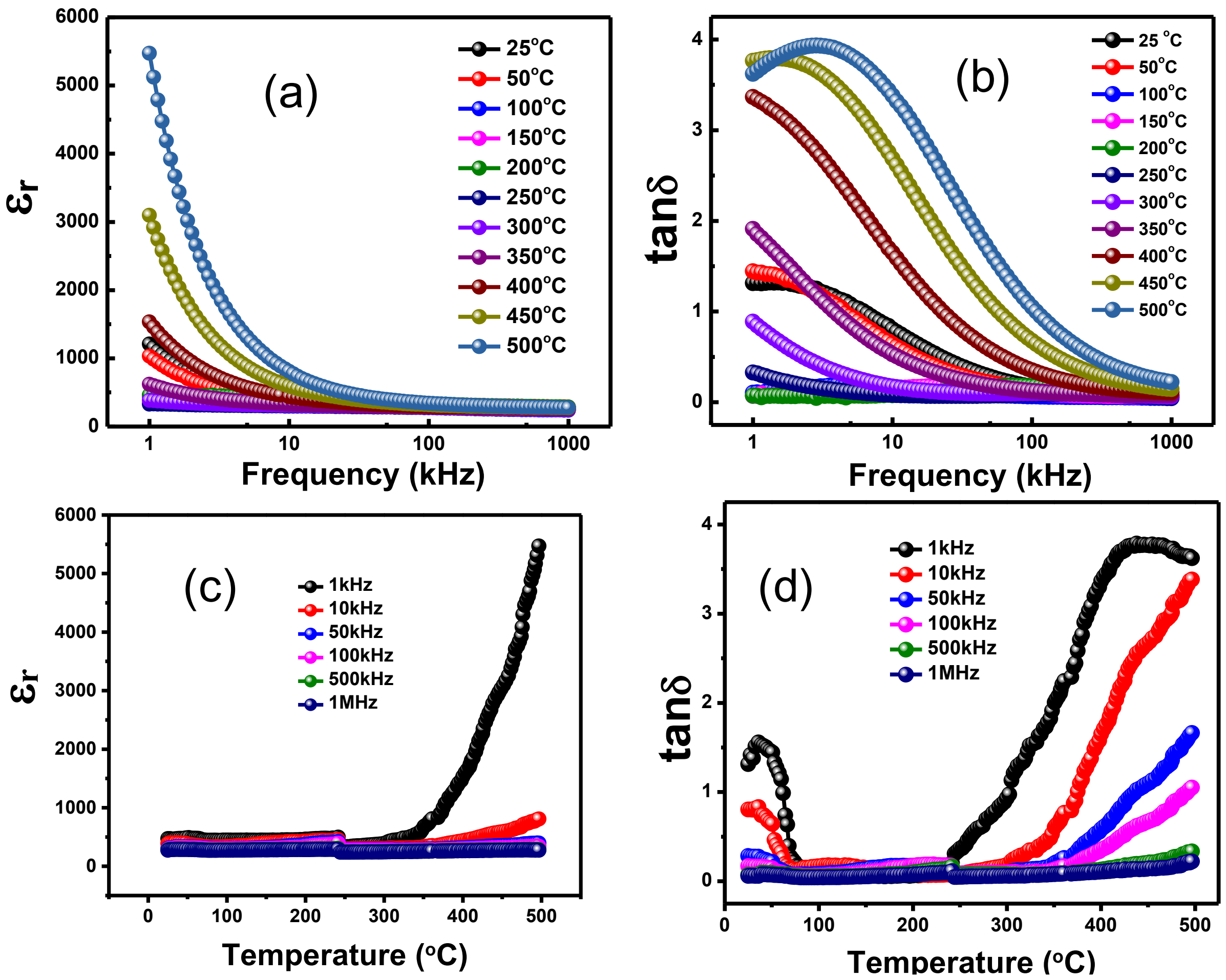

Fig. 4 frequency dependent (a) $\varepsilon_r$, (b) $\tan\delta$, and temperature dependent (c) $\varepsilon_r$, (d) $\tan\delta$ of Mn-KBFO material.

Figure 4(a) shows higher dielectric values at low frequencies that saturate at higher frequencies; the high-frequency response indicates electronic polarisation. In Fig. 4(b), the relaxation peaks shift to higher frequencies, attributed to ion hopping between sites and a shortened relaxation time, indicative of relaxor-like behaviour [47]. Figures 4(c) and (d) plot dielectric parameters from 1 kHz to 1 MHz. With increasing temperature, the relative permittivity $\varepsilon_r$ rises sharply ($\geq 6000$), signalling a colossal dielectric response. In Fig. 4(d), $\tan\delta$ jumps at low temperatures due to oxygen vacancies, becoming more significant as temperature increases.

### 3.6 Conductivity spectra study

The relationship of ac conductance ($\sigma_{ac}$) with dielectric parameters is given by :

$$\sigma_{ac} = 2\pi f \varepsilon_r \varepsilon_0 \tan\delta \qquad (4)$$

The universal dielectric response (UDR) framework and Jonscher’s Power Law (JPL) describe the AC conductivity $\sigma_{ac}$ [48]. At low frequencies, grain boundaries dominate, restricting ion movement. At higher frequencies, conductive grains activate and electronic ions hop, increasing charge transport. Rising temperature reduces barrier effects, boosting high-frequency ac conductivity (Fig. 5(a)). As per Jonscher, both AC and DC conduction mechanisms can contribute across the full frequency spectrum.

$$\sigma_T = \sigma_{dc} + C\omega^n \qquad (5)$$

Here, ‘n’ is the hopping exponent and ‘C’ is the polarizability constant. Jonscher’s power law suggests the high-frequency plateau can arise from combined DC and AC conductivity contributions in the sample.

The low-frequency plateau is attributed to DC conductivity [49]. Additionally, Fig. 5(b) shows how the DC conductivity ($\sigma_{dc}$) varies with the inverse of absolute temperature. This relationship highlights thermally activated conduction processes in the material. The plot shows that σdc increases with increasing temperature, consistent with activated charge transport. The following procedure can describe $\sigma_{dc}$;

$$\sigma_{dc} = \sigma_0 * e^{\wedge} \left(\frac{-E_a}{K_B T}\right) \qquad (6)$$

Here, $K_B$ is Boltzmann’s constant, while $E_a$ and $\sigma_0$ denote the activation energy and the pre-exponential factor, respectively. The $E_a$ (0.644 eV) is calculated from the temperature range between (473 K - 673K).

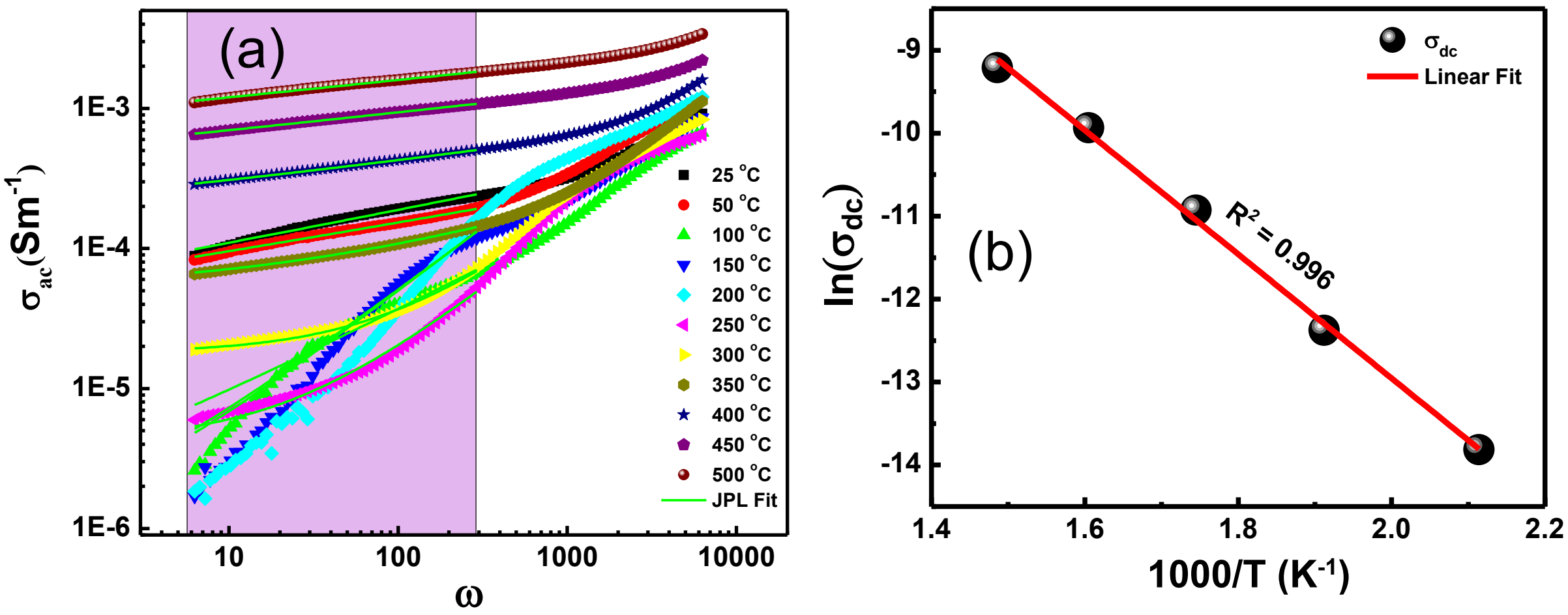

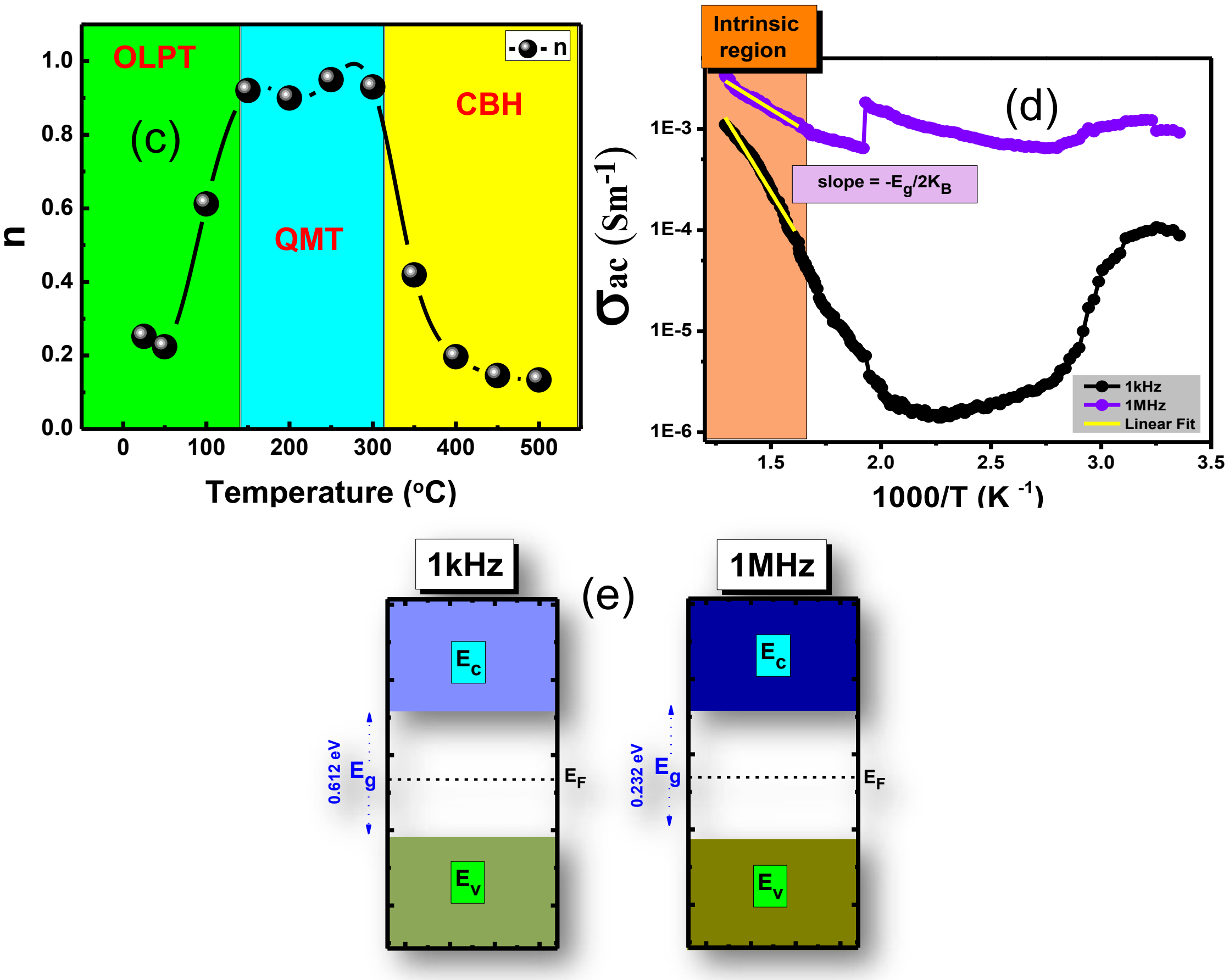

Fig. 5 (a) ‘ω’ dependent $\sigma_{ac}$, (b) invese absolute temperature-dependent $\sigma_{dc}$, (c) variation of ‘n’ with increase in temperature, (d) $\sigma_{ac}$ vs. absolute inverse temperature and (e) electronic band diagram of Mn-KBFO material.

When n = 1, the response is purely Debye; values of n between 0 and 1 indicate non-Debye transport mechanism in the material.

Fig. 5(c) indicates that 3 conduction mechanisms occur in the material. In Overlapping Large Polaron Tunnelling (OLPT) [50] Region (0–150°C), the value of ‘n’ increases from about 0.2 to 0.9 with temperature. The material behaves according to classical Landau theory. Here, Long-range ionic ordering is dominant. In Quantum Mechanical Tunnelling (QMT) [51] Region (150–350°C), the value of ‘n’ remains close to 0.9–1.0. This suggests the Polar nano-regions (PNRs) may contribute to dielectric behaviour. The material exhibits the greatest disorder and the strongest diffuse transition characteristics. In Correlated Barrier

Hopping (CBH) [52] Region (320–550°C), the value of n decreases sharply from about 0.9 to 0.1. This indicates that charge transport is dominated by hopping conduction. Charge carriers hop between localised defect states. Thermal activation increases conductivity and reduces the material’s diffuseness.

For further analysis of the hopping mechanism, the temperature dependence of the dc conductivity has been used to fit the variable-range hopping (VRH) equation [53].

i.e,

$$\sigma_{dc} = \sigma_0 \exp [-(T_F/\mathrm{T})^{1/4}] \qquad (7)$$

where $\sigma_0$ is constant, and $T_F$ is the temperature coefficient. From Fig. 5.1(a), the $T_F$ value is calculated as $4.5 \times 10^9$ K.

Evaluating the activation energy of each temperature in the charged ion density of localised states at the Fermi level ($N_F$) and temperature coefficient ($T_F$) that measures the degree of disorder of the material.

i.e,

$$T_F = \frac{24}{\pi \times K_B \times N_F \times \chi^3} \quad \text{and} \quad N_F = \frac{24}{\pi \times K_B \times T_F \times \chi^3} \qquad (8)$$

Where $\chi$ is the decay length of the localised polaron wave function (cationic distance from the sites of the octahedra). According to the Mott VRH model, the $\chi$ value corresponds to 2.94 Å. The calculated value of $N_F$ is nearly equal to $7.75 \times 10^{17}$ $eV^{-1}$ $cm^{-3}$.

The $E_a$ in at a particular temperature T (K) is given by

$$\mathrm{E_a} = 0.25 \times K_B \times {T_F}^{\frac{1}{4}} \times \mathrm{T(K)}^{\frac{3}{4}} \qquad (9)$$

And the hopping range of polaron H is given by

$$\mathrm{H} = \frac{\chi^{\frac{1}{4}}}{[8\pi \times K_B \times N_F \times T(\mathrm{K})]^{\frac{1}{4}}} \qquad (10)$$

From Equations 9 & 10, Table 2 indicates temperature-dependent $E_a$ and H. The activation energy increases gradually as polaron hopping decreases with increasing temperature.

Table-2 (Variation of Ea and H with respect to temperature)

| Temperature (K) | Activation energy ($E_a$) in eV | Polaron hopping (H) in Å |
| --- | --- | --- |
| 298 | 0.4002 | 35.34 |
| 323 | 0.4251 | 34.63 |
| 373 | 0.4736 | 33.40 |
| 423 | 0.5204 | 32.38 |
| 473 | 0.5659 | 31.49 |
| 523 | 0.6102 | 30.70 |
| 573 | 0.6535 | 29.99 |
| 623 | 0.6958 | 29.35 |
| 673 | 0.7372 | 28.76 |
| 723 | 0.7780 | 28.21 |
| 773 | 0.8180 | 27.71 |

Fig. 5(d) shows the high-temperature intrinsic region, linearly fitted with a slope defined as $-E_g / 2K_B$ [54]. As seen in Fig. 5(e), at lower (1kHz) and higher (1 MHz) frequencies, $E_c$ corresponds to the conduction band, $E_v$ to the valence band, $E_F$ to the Fermi level, and $E_g$ to the electronic bandgap. The bandgap decreases from 0. 612 eV to 0.232 eV because of the rise of the vibrating charged ionic moment in Mn-KBFO.

### 3.7 Impedance and modulus studies

Impedance spectroscopy probes microstructure-driven electronic properties across a wide range of frequencies and temperatures, identifying electrically active regions (grains, grain boundaries, interfaces) via complex impedance analysis.

$$Z^* = Z' + j Z'' \tag{11}$$

Figure 6(a) presents the real part of impedance $Z'$: it is large at low frequencies, then falls with increasing frequency and levels off at high frequencies. The low-frequency dispersion is likely due to high resistivity at grain boundaries, whereas the high-frequency response is essentially frequency-independent [55]. As frequency rises at all temperatures in the high-frequency region, $Z'$ levels off and becomes constant. This behaviour reflects space-charge dispersion arising from reduced barrier effects in the material [56]. Fig. 6(b) shows a similar frequency-dependent pattern for $Z''$ (imaginary part), revealing space-charge polarisation at low frequencies with relaxor-like characteristics [57].

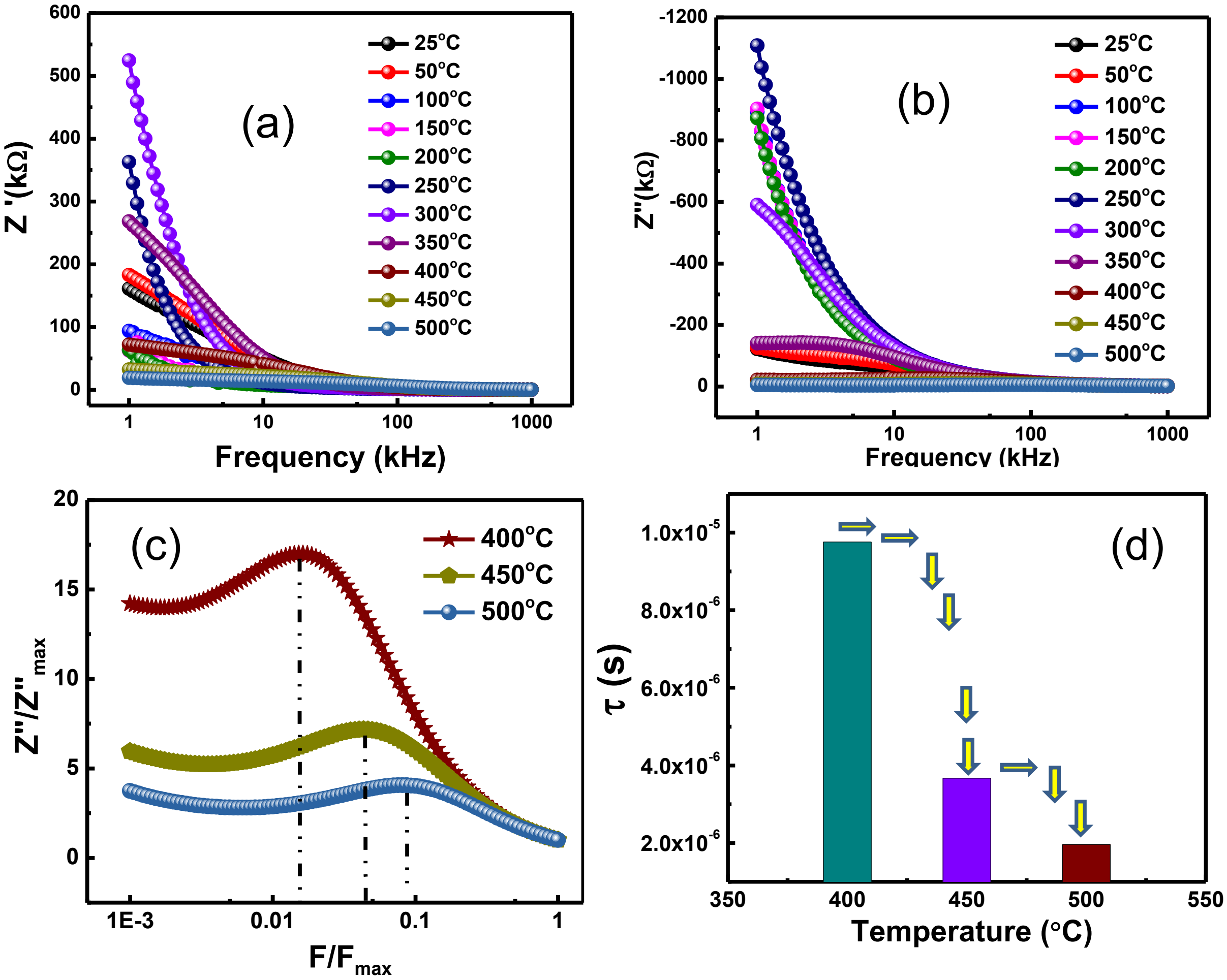

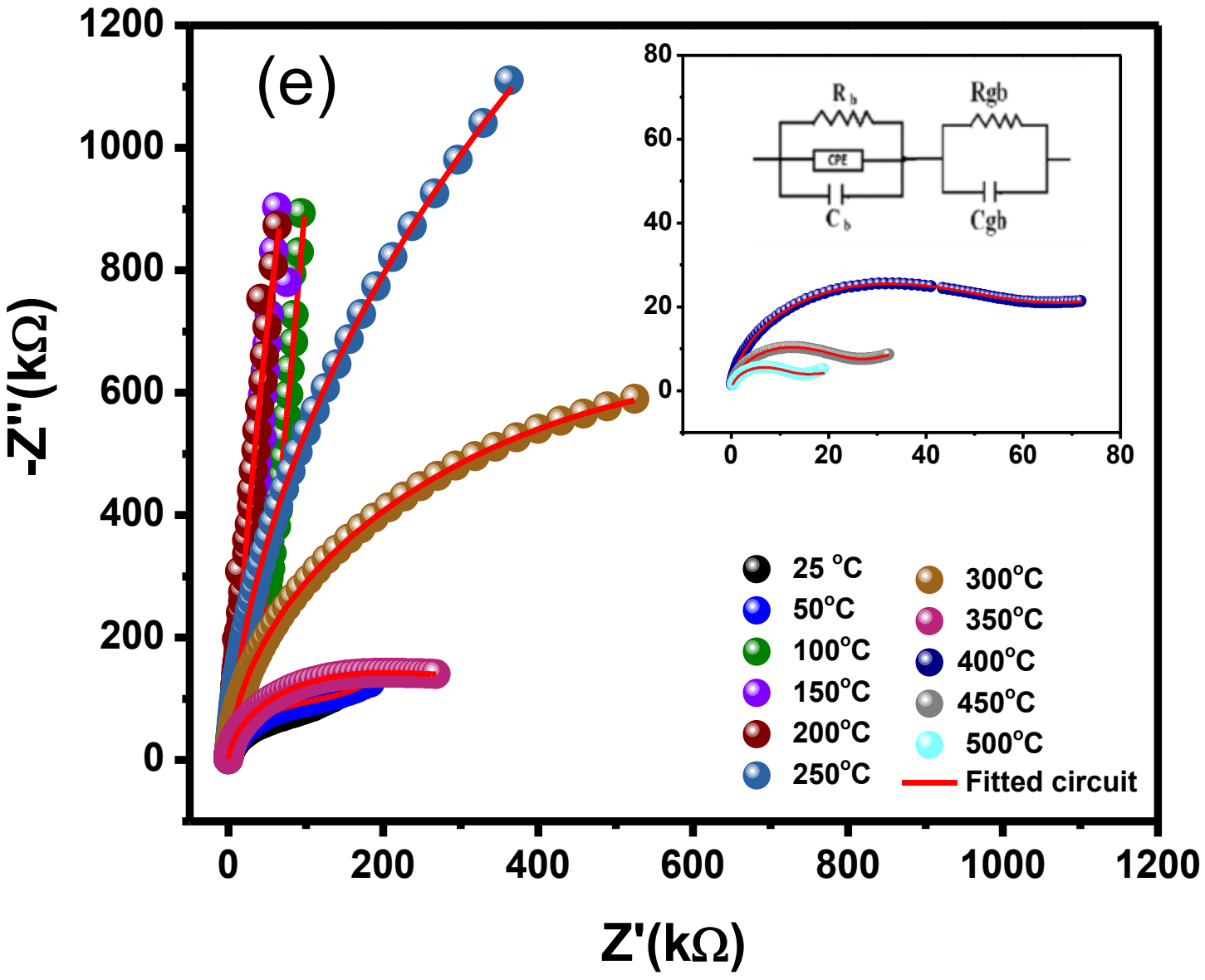

Fig. 6 (a) frequency-dependent $Z'$, (b) frequency-dependent $Z''$, (c) normalized complex impedance with frequency, (d) temperature vs. relaxation time, and (e) Nyquist plot of Mn-KBFO material.

The normalised complex impedance and frequency are shown in Fig. 6(c). The shifting of peak nature corresponds to a decrease in relaxation time (t), as shown in Fig. 6(d).

Here,

$$\tau = 1/2\pi f_{max} \quad (11)$$

In the temperature range of 25 – 500 °C, Fig. 6 (e) shows the Nyquist plot (variation of $Z'$ with $Z''$). The Nyquist plot reveals contributions from grain, grain boundaries, and the electrode. ZSIMPWIN fits experimental data with theoretical models, showing semicircles at higher temperatures. RC networks are applied [58], and the CQR–CR circuit models grain and grain-boundary responses, suggesting semiconducting behaviour.

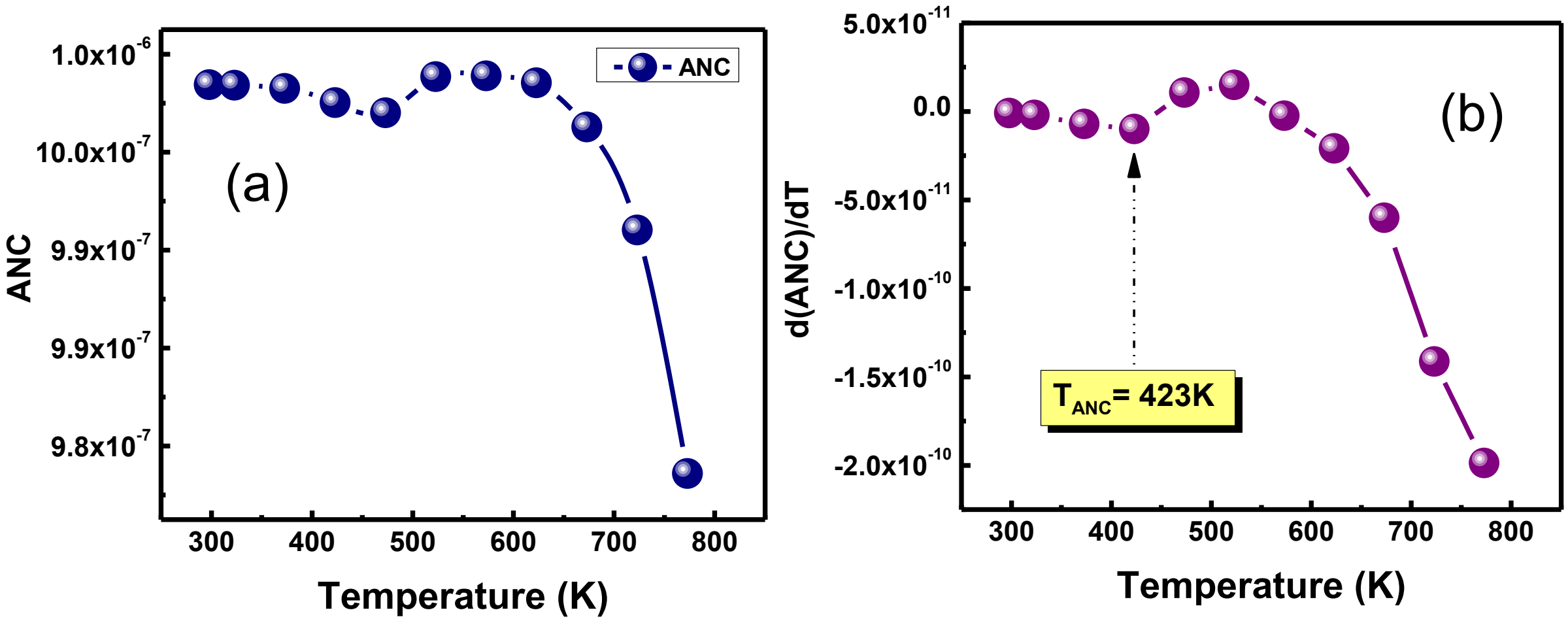

Fig. 6.1 (a) temperature-dependent ANC, and (b) temperature-dependent d(ANC)/dT of Mn-KBFO material.

The intrinsic nature of the sample is reflected by the average normalised change (ANC). It can be analysed to understand better how the real part of the impedance varies with temperature, as shown in Fig. 6.1(a). The ANC value is calculated from the following equation [59]:

$$\mathrm{ANC} = \Delta Z'/\Delta f \times Z_0 \tag{12}$$

$\Delta Z'$ is defined as the difference between the low-frequency and high-frequency values of $Z'$, i.e., $\Delta Z' = Z'_{low} - Z'_{high}$. $\Delta f$ is the frequency span, $\Delta f = f_{high} - f_{low}$. $Z_0$ denotes the extrapolated $Z'$ value at zero frequency, obtained by extending the low-frequency plateau.

The ANC falls with rising temperature, indicating multiple conduction mechanisms and a decline in trapped-charge density as temperature increases [60], consistent with section 3.4. Figure 6.1(b) displays the temperature derivative of ANC (dANC/dT). The $T_{ANC}$ is calculated as 423 K (150 ºC). It means this temperature is the critical point at which the conduction mechanism changes its original conduction state to another.

The measured impedance data is mathematically transformed to produce complex modulus spectra. Mathematically:

$$M^* = \omega C_0 [\omega R^2 C/ (1+ (\omega\tau)^2)] + \omega C_0 [R/(1+ (\omega\tau)^2) \qquad (13)$$

Here, $C_0 = \varepsilon_0 A/d$, where $\varepsilon_0$ is the permittivity, and A and d are the sample area and thickness; Fig. 6.2 (a) and (b) plot the real ($M'$) and imaginary ($M''$) parts of the modulus across frequencies at increased temperatures.

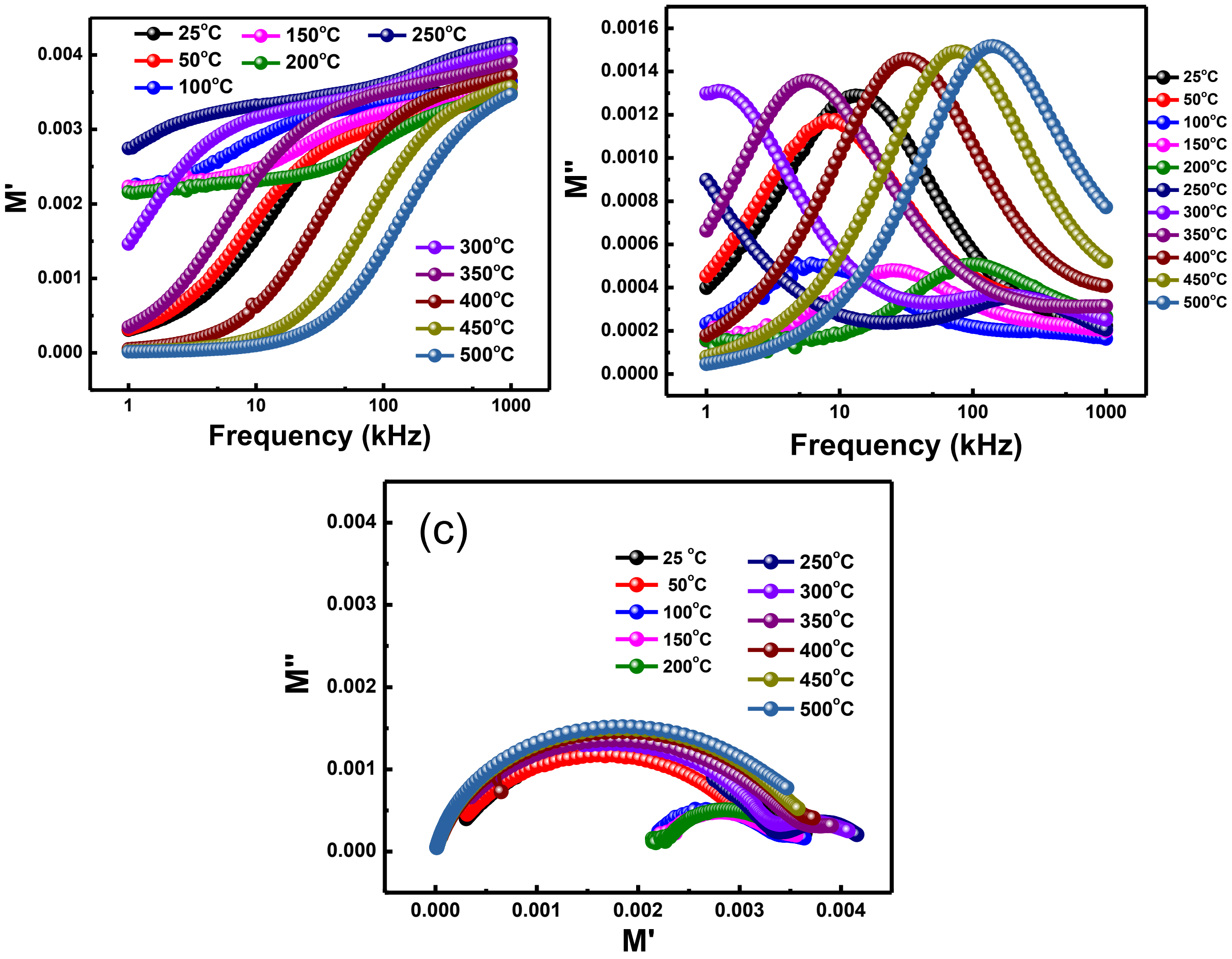

Fig. 6.2 Frequency-dependent (a) $M'$, & (b) $M''$, and (c) real with imaginary modulus behaviour of Mn-KBFO material.

At low frequencies, the real modulus tends toward zero across temperatures, reflecting negligible electrode polarisation. Conduction arises from short-range mobile carriers without a restoring force. The imaginary modulus versus frequency (Fig. 6.2(b)) shows temperature-dependent peak shifts, indicating thermally activated relaxation and non-Debye behaviour.

Curve merging at extreme frequencies likely results from reduced interfacial charge effects [61]. Figure 6.2(c) presents semicircular arcs measured at various temperatures, reflecting the semiconducting nature and further supporting a thermally activated conduction mechanism. The temperature-dependent arc behaviour indicates increased charge mobility with heating, reinforcing the view of temperature-driven transport processes.

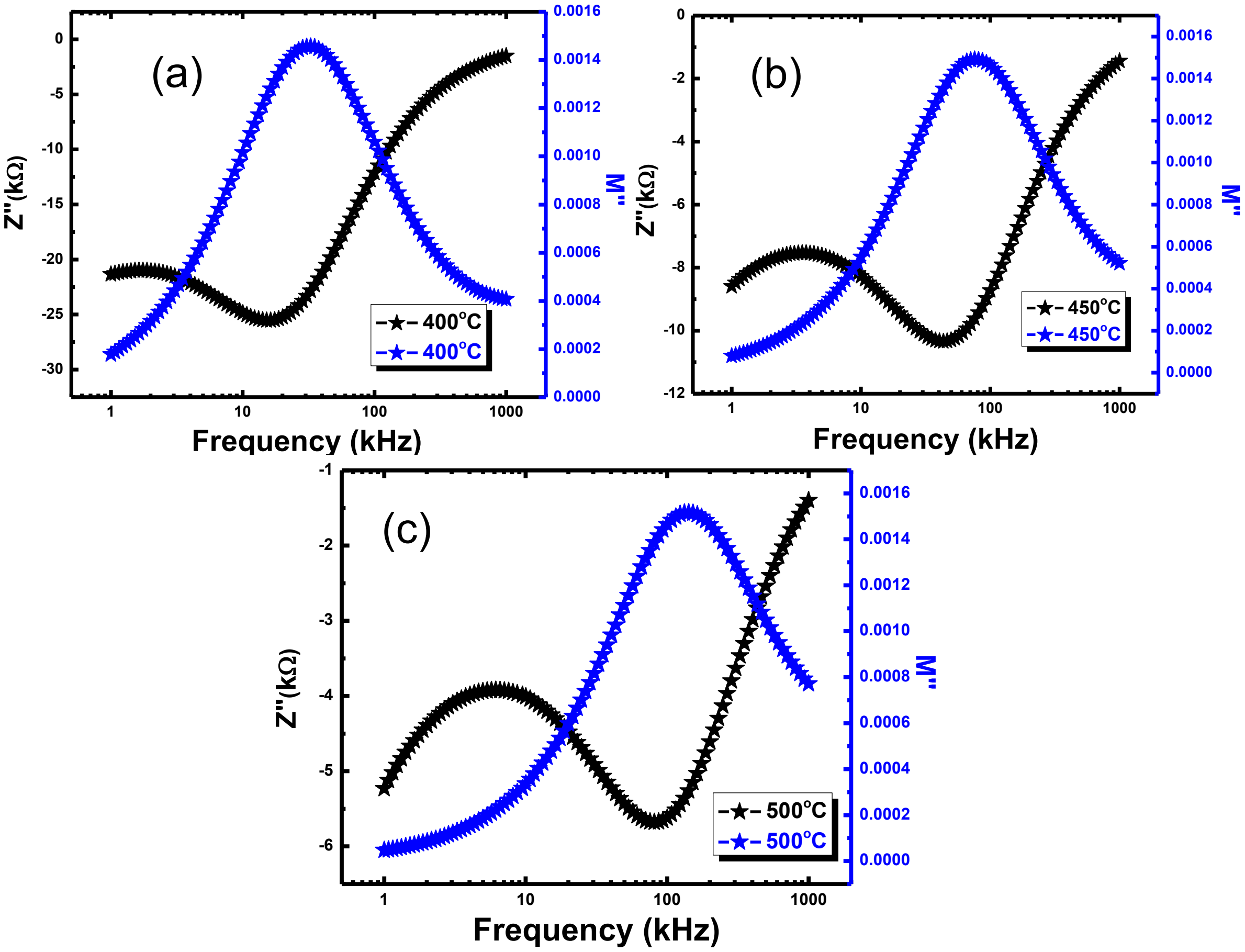

Fig. 6.3 Frequency-dependent $Z''$ vs. $M''$ (a) 400 ºC, (b) 450 ºC, (c) 500 ºC of Mn-KBFO material.

In Fig. 6 .3, the frequency dependence of the imaginary impedance ($Z''$) and imaginary modulus ($M''$) at 400°C, 450°C, and 500°C reveals a thermally activated relaxation process. As the temperature rises, relaxation peaks shift to higher frequencies, indicating shorter relaxation times and increased charge-carrier mobility. The close correspondence between the $Z''$ and $M''$ peak positions suggests that the same charge carriers are responsible for both conductivity and dielectric relaxation. Furthermore, the broad nature of the peaks confirms non-Debye relaxation behaviour arising from a distribution of relaxation times. The observed characteristics indicate that electrical transport is predominantly thermally activated, with charge carriers moving within the material.

## 3.6 Thermistor application analysis

A thermistor functions by exhibiting a temperature-dependent resistance. There are two main types: PTC thermistors, whose resistance increases with temperature, and NTC thermistors, whose resistance decreases with temperature. This section examines the resistance–temperature relationship. Figure 7(a) shows resistance measured between 300 °C and 500 °C (573–773 K). Across this range, the resistance steadily decreases with increasing temperature, indicating an NTC (negative temperature coefficient of resistance) behaviour [62]. Such a decline reflects enhanced charge carrier activity or reduced barrier effects at higher temperatures, typical of thermistors used for temperature sensing and control. The observed NTCR characteristic confirms the material’s suitability for applications requiring predictable resistance drops with heating, and the plotted data allow the extraction of parameters such as activation energy and sensitivity for sensor design and calibration.

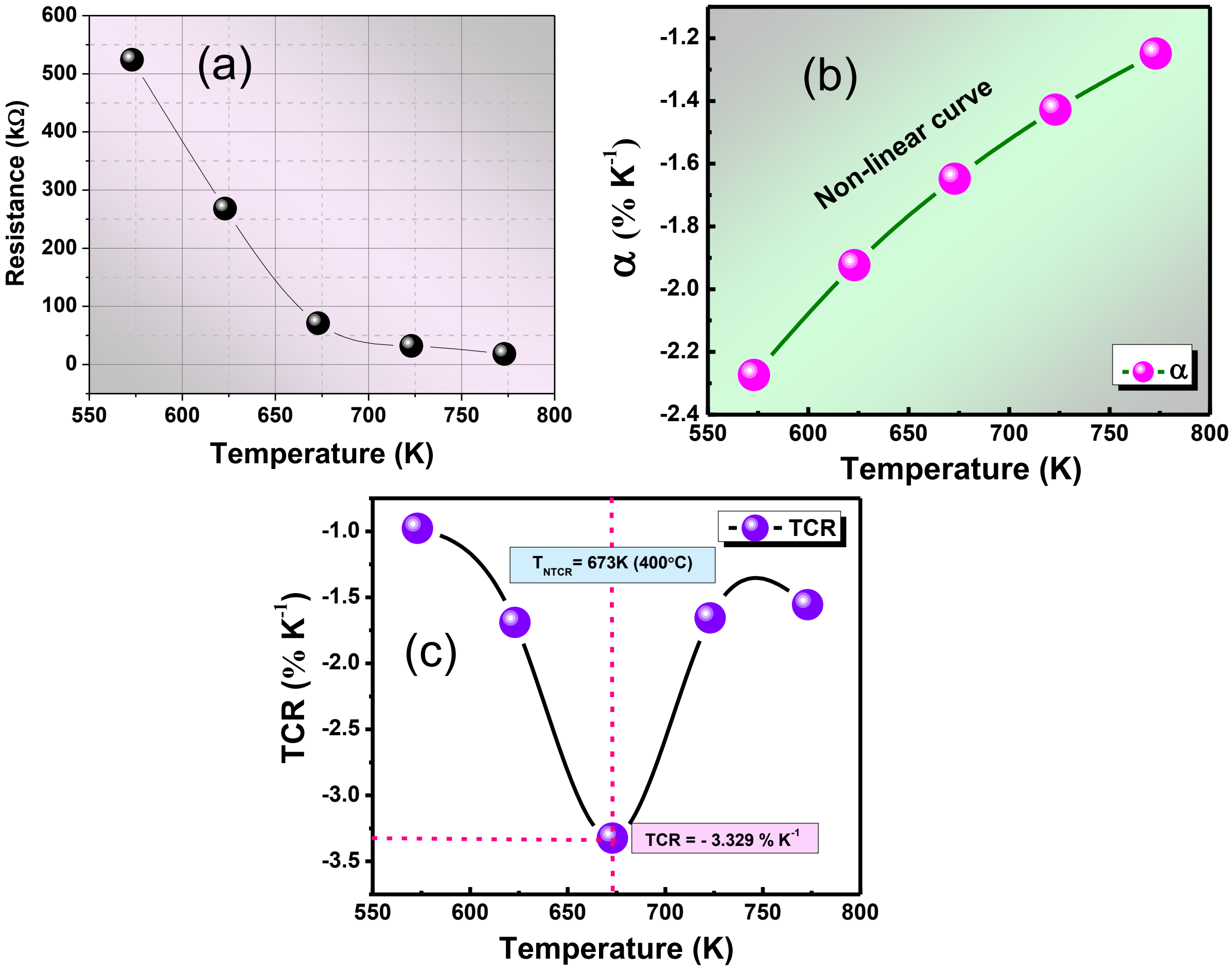

Fig. 7 (a) Resistance behavior w.r.t. temperature, (b) sensitivity factor ‘α’ vs. temperature and (c) temperature vs. TCR of Mn-KBFO material.

For the operation of thermistors, the physical parameters such as temperature coefficient of resistance (TCR) [63], sensitivity factor (α) [64], stability factor (Sf) [65] and thermistor constant (β) [66] need to be addressed. All the parameters are derived using the following relationships;

$$\beta_{(573/773\ K)} = \frac{ln\ \frac{R_{573\ K}}{R_{773\ K}}}{\frac{1}{T_{573\ K}} - \frac{1}{T_{773\ K}}} \tag{14}$$

$$\text{TCR} = 1/\text{R} \times (\text{dR/dT}) \times 100\% \tag{15}$$

$$\alpha = -\frac{\beta}{T^2} \times 100 \tag{16}$$

$$\text{S}_\text{f} = \log \left(\frac{R_{max}}{R_{min}}\right) \tag{17}$$

Here, $R_{573\ K}$ and $R_{773\ K}$ resistances, while $T_{573K}$ and $T_{773K}$ denotes the temperatures, respectively.

In Fig. 7 (b), the non–linear curve between ‘α’ vs. temperature shows that the sensitivity value rises with a temperature rise. It is most essential for the NTC thermistor phenomena. The variation in TCR with increasing temperature is shown in Fig. 7(c). The compound exhibits a remarkably high TCR, reaching -3.329 % $K^{-1}$ at $T_{NTCR}$ = 673 K. Therefore, the temperature 673K (400 $^{o}C$) is most likely good for the working temperature of the Mn-KBFO electronic compound.

Table-3 (comparision of thermistor parameter β )

| Materials | TCR Temperature (K) | β (K) | Ref. |
| --- | --- | --- | --- |
| $Pr_{0.7}Ca_{0.3}Mn_{0.8}Cr_{0.2}O_3$ | 100 | 1496 | [67] |
| $Pr_{0.7}Ca_{0.3}Mn_{0.85}Cr_{0.15}O_3$ | 90 | 1350 | [68] |
| Mn-V-O 12 | 300 | 1620.6 | [69] |
| Mn-V-O 3 | 300 | 5208.3 | [69] |
| $Mn_{1.56}Co_{0.96}Ni_{0.48}O_4$ | 295 | 2972 | [70] |
| 5% Mn-$KBiFe_2O_5$ | 673 | 7465.83 | This work |

The most important factors, β and Sf, for Mn-KBFO are determined to be 7465.83 and 1.464, respectively. All the compared thermistor parameters are illustrated in Table 3. The Mn-KBFO material exhibits a noticeable negative temperature coefficient and a stable resistance drop with heating, making it highly suitable for NTC thermistors and offering reliable sensitive performance in temperature-sensing applications.

## 4. Conclusion

Manganese-substituted brownmillerite (Mn-KBFO) was synthesized by a conventional solid-state sintering route. The X-ray diffraction pattern was indexed using N-TREOR09 and PIRUM and then refined by the Le Bail method. The pattern confirmed a monoclinic structure, and the low reliability factors (Rp = 5.08%, Rwp = 6.49%) support successful phase formation. Analysis of the AC conductivity and electric modulus spectra points to three conduction mechanisms: overlapping large polaron tunnelling (OLPT), quantum mechanical tunnelling (QMT), and correlated barrier hopping (CBH). The same data show semiconductor-like behaviour and long-range hopping of charge carriers. The impedance data are well described by a parallel (CQR)(CR) equivalent circuit, which separates the contributions of grains and grain boundaries. As the temperature rises, the activation energy increases from 0.40 to 0.818 eV, while the polaron hopping distance ($R_H$) decreases from 35.34 to 27.71 Å. Over the same range, the electrical band gap narrows from 0.612 to 0.232 eV, which we attribute to thermally activated charge carriers in the lattice. The average normalized change temperature ($T_{ANC}$) is 423 K (150 °C). This marks the critical point at which the dominant conduction mechanism switches from one regime to another. The material also shows a thermistor constant of $\beta$ = 7465.83 K, a stability factor of $S_f$ = 1.464, and a high temperature coefficient of resistance, reaching −3.329% $K^{-1}$ at $T_{NTCR}$ = 673 K. In addition, KBFO exhibits a dual optical band gap, and the gap narrows because of the $Mn^{3+}/Mn^{2+}$ mixed valence. Together, these results make Mn-KBFO a promising material for next-generation high-temperature NTC thermistors and optoelectronic devices.

## Acknowledgement

The work is funded by the National Research Foundation of Korea (NRF) grant funded by the Korea government (MSIT) (No. RS-2025-02217073) and the Global - Learning &

Academic research institution for Master's·PhD students, and Postdocs (LAMP) Program of the NRF grant funded by the Ministry of Education (Grant No. RS-2024–00443714). This research was also supported by Basic Science Research Program through the National Research Foundation of Korea (NRF) funded by the Ministry of Education (RS-2021-NR060140).

## Data and code accessibility

The author will provide the study data upon reasonable request.

## Declaration of Competing Interest

The authors declare no known financial conflicts of interest or close personal relationships that could have influenced this research.

## References

[1] Feteira, A. (2009). Negative temperature coefficient resistance (NTCR) ceramic thermistors: an industrial perspective. Journal of the American Ceramic Society, 92(5), 967-983.

[2] Yang, L., Kong, X., Li, F., Hao, H., Cheng, Z., Liu, H., ... & Zhang, S. (2019). Perovskite lead-free dielectrics for energy storage applications. Progress in Materials Science, 102, 72-108.

[3] Li, J., Li, F., Xu, Z., & Zhang, S. (2018). Multilayer lead-free ceramic capacitors with ultrahigh energy density and efficiency. Advanced Materials, 30(32), 1802155.

[4] Ding, Y., Que, W., He, J., Bai, W., Zheng, P., Li, P., ... & Zhai, J. (2022). Realizing high-performance capacitive energy storage in lead-free relaxor ferroelectrics via synergistic effect design. Journal of the European Ceramic Society, 42(1), 129-139.

[5] Jayakrishnan, A. R., Silva, J. P. B., Kamakshi, K., Dastan, D., Annapureddy, V., Pereira, M., & Sekhar, K. C. (2023). Are lead-free relaxor ferroelectric materials the most promising candidates for energy storage capacitors?. Progress in Materials Science, 132, 101046.

[6] Xie, B., Wu, Q., Yu, C., Wu, S., Zhang, J., Liu, Z., ... & Li, T. (2026). Local Structure Strategies Promoting Lead-Free Dielectric Energy-Storage Applications. Small, e12097.

[7] Yang, Z., Du, H., Jin, L., & Poelman, D. (2021). High-performance lead-free bulk ceramics for electrical energy storage applications: design strategies and challenges. Journal of Materials Chemistry A, 9(34), 18026-18085.

[8] Jeen, H., Choi, W. S., Freeland, J. W., Ohta, H., Jung, C. U., & Lee, H. N. (2013). Topotactic phase transformation of the brownmillerite SrCoO2. 5 to the perovskite SrCoO3-\delta. arXiv preprint arXiv:1307.3932.

[9] Andiyappan, K., & Ramalingam, S. (2024). Intensification of bio-synthesis of zirconium oxide (ZrO2) nanoparticles derived from novel Crescentia Cujete fruits: Effects on diesel engine characteristics powered by waste engine oil methyl ester-diesel blend. Chemical Engineering and Processing-Process Intensification, 195, 109642.

[10] Kistan, A., Mohan, S., Mahalakshmi, S., Jayanthi, A., Ramya, A. J., & Karthik, P. S. (2024). Sol-Gel technique, characterization and photocatalytic degradation activity of Manganese doped ZnO nanoparticles. Main Group Chemistry, 23(1), 17-30.

[11] Nisha, U. M., Venkatesh, D., Arulmurugan, S., Kistan, A., Rajeswaran, P., & Karthik, P. S. (2024). Assessment of solar light sensitive Chitosan integrated CeO2-CuO ternary composites for the efficient degradation of Malachite Green, Acid Blue 113 dyes and microbial studies. Inorganic Chemistry Communications, 160, 111942.

[12] Waerenborgh, J. C., Rojas, D. P., Vyshatko, N. P., Shaula, A. L., Kharton, V. V., Marozau, I. P., & Naumovich, E. N. (2003). Fe4+ formation in brownmillerite CaAl0. 5Fe0. 5O2. 5+ δ. Materials Letters, 57(28), 4388-4393.

[13] Chandrakanta, K., Jena, R., Sahu, D. P., & Singh, A. K. (2023). Magnetic, magnetodielectric, and magnetoimpedance correlations in co-substituted (Co, Ho) KBiFe2O5 at room temperature. Journal of Alloys and Compounds, 938, 168432.

[14] Vavilapalli, D. S., Peri, R. G., Sridharan, K., Rao, M. R., & Singh, S. (2023). Enhanced photocatalytic and photoelectrochemical performance of KBiFe2O5/g-C3N4 heterojunction photocatalyst under visible light. Physica B: Condensed Matter, 648, 414411.

[15] Panda, D., Hota, S. S., & Choudhary, R. N. P. (2023, June). Frequency and temperature dependence brownmillerite perovskite KBiFe 2 O 5 for thermo-electronic application. In 2023 International Conference in Advances in Power, Signal, and Information Technology (APSIT) (pp. 25-28). IEEE.

[16] Apostolov, A., Apostolova, I., & Wesselinowa, J. (2023). Multiferroic Properties of Co, Ru, and La Ion Doped KBiFe2O5. Materials, 17(1), 1.

[17] Melo, G. H., Gualdi, A. J., & Bretas, R. E. (2022). Synthesis of KBiFe2O5 by electrospinning: Structural, optical, and magnetic properties. Open Ceramics, 12, 100297.

[18] Jalaja, M. A., & Dutta, S. (2019). Improved ferroelectric properties in KBiFe2O5-polymer composite film. Ceramics International, 45(8), 10044-10047.

[19] Zhang, G., Liu, F., Gu, T., Zhao, Y., Li, N., Yang, W., & Feng, S. (2017). Enhanced ferroelectric and visible-light photoelectric properties in multiferroic KBiFe2O5 via pressure-induced phase transition. Advanced Electronic Materials, 3(3), 1600498.

[20] Zhang, M., Wang, Z., Lin, S., Wang, Y., & Pan, Y. (2017). Investigation on a new multiferroic compound KBiFe2O5: Structural, optical, electrical and magnetic properties. Journal of Alloys and Compounds, 699, 561-566.

[21] Zhai, X., Deng, H., Zhou, W., Yang, P., Chu, J., & Zheng, Z. (2015). Optical and magnetic properties of KBiFe2O5 thin films fabricated by chemical solution deposition. Materials Letters, 161, 423-426.

[22] Rai, R., & Molli, M. (2021). Effect of different complexing agents on the magnetic, optical and photocatalytic properties of sol–gel synthesized KBiFe2O5. Bulletin of Materials Science, 44(1), 34.

[23] Rai, R., & Molli, M. (2019). Effect of La doping on structural, magnetic, and optical properties of KBiFe2O5. Journal of Materials Science: Materials in Electronics, 30(4), 4318-4325.

[24] Rai, R., & Molli, M. (2019). Magnetic, optical and photocatalytic properties of yttrium doped KBiFe2O5. Applied Physics A, 125(12), 878.

[25] Nonato, A., Lima, P. H. M., Ferreira, W. C., Silva, R. X., Costa, N. L. M., Paschoal, A. R., ... & Paschoal, C. W. A. (2019). Pressure-induced structural phase transition in multiferroic KBiFe2O5. Journal of Alloys and Compounds, 787, 1195-1203.

[26] Deng, H., Zhang, M., Zhong, Q., Wei, J., & Yan, H. (2014). Effect of Mn doping on multiferroic properties in Bi0. 8Ba0. 2FeO3 ceramics. Ceramics International, 40(4), 5869-5872.

[27] Altomare, A., Corriero, N., Cuocci, C., Falcicchio, A., Moliterni, A., & Rizzi, R. (2015). EXPO software for solving crystal structures by powder diffraction data: methods and application. Crystal Research and Technology, 50(9-10), 737-742.

[28] Altomare, A., Capitelli, F., Corriero, N., Cuocci, C., Falcicchio, A., Moliterni, A., & Rizzi, R. (2018). The Rietveld refinement in the EXPO software: A powerful tool at the end of the elaborate crystal structure solution pathway. Crystals, 8(5), 203.

[29] Altomare, A., Cuocci, C., Moliterni, A., & Rizzi, R. (2019). Indexing using N-TREOR09.

[30] Nagy, E., Kristály, F., & Mertinger, V. (2020, August). Application of Rietveld refinement in orientated material structures. In IOP Conference Series: Materials Science and Engineering (Vol. 903, No. 1, p. 012028). IOP Publishing.

[31] Bezzon, V. D. N., da Silva Pinto, R., de Araújo, G. L. B., de Lima, J. C., & Ferreira, F. F. (2022). Describing the Influence of Ball-milling on the Amorphization of Flubendazole Using the PDF and RMC Methods with X-ray Powder Diffraction Data. Journal of Pharmaceutical Sciences, 111(11), 3054-3063.

[32] Wang, X., Tan, S., Yang, X. Q., & Hu, E. (2020). Pair distribution function analysis: Fundamentals and application to battery materials. Chinese Physics B, 29(2), 028802.

[33] Panda, D., Hota, S. S., & Choudhary, R. N. P. (2023). Investigation of structural, microstructural, dielectric, and electrical characteristics of a new lead-free compound: Ca3Bi2MoO9. Journal of Materials Science: Materials in Electronics, 34(27), 1908.

[34] Duffy, A., Yates, B., & Takacs, P. (2012, October). Using MountainsMap (Digital Surf) surface analysis software as an analysis tool for x-ray mirror optical metrology data. In Advances in Metrology for X-Ray and EUV Optics IV (Vol. 8501, pp. 43-51). SPIE.

[35] Vavilapalli, D. S., Behara, S., Peri, R. G., Thomas, T., Muthuraaman, B., Rao, M. R., & Singh, S. (2022). Enhanced photo-fenton and photoelectrochemical

activities in nitrogen doped brownmillerite KBiFe2O5. Scientific Reports, 12(1), 5111.

[36] Hao, P., Zhu, T., Su, Q., Lin, J., Cui, R., Cao, X., ... & Pan, A. (2018). Electrospun single crystalline fork-like K2V8O21 as high-performance cathode materials for lithium-ion batteries. Frontiers in Chemistry, 6, 195.

[37] Vavilapalli, D. S., Banik, S., Kandasami, A., Rao, M. R., & Singh, S. (2021). Nitrogen-ion implantation induced bandgap tailoring in multifunctional brownmillerite KBiFe2O5. ECS Journal of Solid State Science and Technology, 10(6), 061010.

[38] Feng, D., Gao, T. N., Zhang, L., Guo, B., Song, S., Qiao, Z. A., & Dai, S. (2020). Boosting high-rate zinc-storage performance by the rational design of Mn2O3 nanoporous architecture cathode. Nano-Micro Letters, 12(1), 14.

[39] Ji, D., Zhou, H., Zhang, J., Dan, Y., Yang, H., & Yuan, A. (2016). Facile synthesis of a metal–organic framework-derived Mn2O3 nanowire coated three-dimensional graphene network for high-performance free-standing supercapacitor electrodes. Journal of Materials Chemistry A, 4(21), 8283-8290.

[40] Zakaria, M. B., Li, C., Pramanik, M., Tsujimoto, Y., Hu, M., Malgras, V., ... & Yamauchi, Y. (2016). Nanoporous Mn-based electrocatalysts through thermal conversion of cyano-bridged coordination polymers toward ultra-high efficiency hydrogen peroxide production. Journal of Materials Chemistry A, 4(23), 9266-9274.

[41] Zhang, N., Chen, D., Niu, F., Wang, S., Qin, L., & Huang, Y. (2016). Enhanced visible light photocatalytic activity of Gd-doped BiFeO3 nanoparticles and mechanism insight. Scientific reports, 6(1), 26467.

[42] Melo, A. J. L., Nicácio, T. C. N., Neto, N. A., Teodoro, M. D., Bomio, M. R. D., & Motta, F. V. (2025). Enhanced Solar Photocatalysis using Nd-doped TiO2 Nanofibers from Electrospinning. Materials Today Communications, 113946.

[43] Su, C., Tang, H., Ge, Y., Huo, G., Ye, Y., Xu, H., ... & Chen, S. (2026). Unveiling the dual bandgap structure and multiferroic coupling in KBiFe2O5: a combined experimental and first-principles investigation. NPG Asia Materials.

[44] Gao, R., Zhang, Q., Xu, Z., Wang, Z., Chen, G., Deng, X., ... & Cai, W. (2019). A comparative study on the structural, dielectric and multiferroic properties of Co0. 6Cu0. 3Zn0. 1Fe2O4/Ba0. 9Sr0. 1Zr0. 1Ti0. 9O3 composite ceramics. Composites Part B: Engineering, 166, 204-212.

[45] Gao, R., Wang, Z., Chen, G., Deng, X., Cai, W., & Fu, C. (2018). Influence of core size on the multiferroic properties of CoFe2O4@ BaTiO3 core shell structured composites. Ceramics International, 44, S84-S87.

[46] Kumar, D. S., Naidu, K. C. B., Rafi, M. M., Nazeer, K. P., Begam, A. A., & Kumar, G. R. (2018). Structural and dielectric properties of superparamagnetic iron oxide nanoparticles (SPIONs) stabilized by sugar solutions. Mater Sci Pol, 36, 123-133.

[47] Arya, A., & Sharma, A. L. (2018). Effect of salt concentration on dielectric properties of Li-ion conducting blend polymer electrolytes. Journal of Materials Science: Materials in Electronics, 29(20), 17903-17920.

[48] Tiwari, J. P., &Shahi, K. (2007). Super-linear frequency dependence of ac conductivity of disordered Ag2S–Sb2S3 at cryogenic temperatures. Philosophical Magazine, 87(29), 4475-4500.

[49] M. Yildirim, A. Kocyigit, A systematic study on the dielectric relaxation, electric modulus and electrical conductivity of Al/Cu: tiO 2 = N-Si (Mos) structures/capacitors, Surface Rev. Lett. 27 (2020) 1950217-12.

[50] Megdiche, M., Perrin-Pellegrino, C., & Gargouri, M. (2014). Conduction mechanism study by overlapping large-polaron tunnelling model in SrNiP2O7 ceramic compound. Journal of alloys and compounds, 584, 209-215.

[51] Karmakar, S., Ashok, K., Basha, N. H., Koochana, P. K., Boddhula, R., Patwari, M., ... & Borkar, H. (2026). Origin of giant dielectric permittivity and localized polaron-supported electrical conduction in CaCu3Ti4O12 for extreme environment energy storage applications. Scientific Reports.

[52] Jamil, A., & Rafiq, M. A. (2022). Low-temperature electrical properties and correlated barrier hopping conduction mechanism in CdTiO 3. Mater. Innov., 2(3), 92-100.

[53] Yamamoto, T., Ogata, M., & Fukuyama, H. (2022). Thermoelectric effect in mott variable-range hopping. Journal of the Physical Society of Japan, 91(4), 044704.

[54] Panda, D., Hota, S. S., Dash, S. K., Patel, D. K., & Choudhary, R. N. P. (2024). Development of a lead-free colossal dielectric material barium bismuth ferrous oxide for electronic devices. Ceramics International, 50(11), 20098-20107.

[55] Ansari, S. A., Nisar, A., Fatma, B., Khan, W., &Naqvi, A. H. (2012). Investigation on structural, optical and dielectric properties of Co doped ZnO

nanoparticles synthesized by gel-combustion route. Materials Science and Engineering: B, 177(5), 428-435.

[56] Iqbal, Y., Shah, W. H., Khan, B., Javed, M., Ullah, H., Khan, N., ...&Safeen, A. (2023). Small polaron hopping transport mechanism, dielectric relaxation and electrical conduction in NiAl2O4 electro-ceramic spinel oxide. PhysicaScripta, 98(6), 065951.

[57] Kumari, K., Prasad, K., &Choudhary, R. N. P. (2008). Impedance spectroscopy of (Na0. 5Bi0. 5)(Zr0. 25Ti0. 75) O3 lead-free ceramic. Journal of alloys and compounds, 453(1-2), 325-331.

[58] Panda, B., Sahu, P., & Choudhary, R. N. P. (2023). Comparative studies of electrical, dielectric, ferroelectric, and magnetic properties of two BiFeO3-based ceramics:(BiCa)(FeTi2) O8 and (BiSr)(FeTi2) O8. Journal of Magnetism and Magnetic Materials, 565, 170223.

[59] Hanen, R., Mleiki, A., Rahmouni, H., Guermazi, N., Khirouni, K., & Cheikhrouhou, A. (2020). Study of electrical properties of (Pr/Ca/Pb) MnO3 ceramic. Journal of Materials Science: Materials in Electronics, 31(19), 16830-16837.

[60] Rahmouni, H., Cherif, B., Smari, M., Dhahri, E., Moutia, N., & Khirouni, K. (2015). Effect of exceeding the concentration limit of solubility of silver in perovskites on the dielectric and electric properties of half doped lanthanum–calcium manganite. Physica B: Condensed Matter, 473, 1-6.

[61] Hu, L., Wang, W., Yu, S., Ma, D., Lv, J., Zhong, Y., ... & Takada, T. (2023). Interface charge characteristics in polymer dielectric contacts: Analysis of acoustic approach and probe microscopy. Advanced Materials Interfaces, 10(16), 2300087.

[62] Mahani, R. M., & Abdel Aziz, D. A. (2020). A Thermistor with Variable Rate of Negative Temperature Coefficient of Resistance Made from Egyptian Raw Materials: Mahani and Abdel Aziz. Journal of Electronic Materials, 49(12), 7443-7447.

[63] Ouni, I., Moualhi, Y., & Rahmouni, H. (2025). Thermistor and capacitor parameter analysis through electrical and dielectric investigations of manganite systems for technological applications. Sensors and Actuators A: Physical, 384, 116300.

[64] Zhang, B., Zhao, Q., Chang, A., Ye, H., Chen, S., & Wu, Y. (2014). New negative temperature coefficient thermistor ceramics in Mn-doped CaCu3−xMnxTi4O12 (0≤ x≤ 1) system. Ceramics International, 40(7), 11221-11227.

[65] K Sahu, A., Mallick, P., Satpathy, S. K., & Behera, B. (2021). Effect on structural, electrical and temperature sensing behavior of neodymium doped bismuth ferrite. Advanced Materials Letters, 12(7), 1-7.

[66] Panda, D., Hota, S. S., & Choudhary, R. N. P. (2024). Development of a complex strontium bismuth molybdate material: Microstructural, electrical, and leakage current characteristics for storage and electronic device application. Materials Research Bulletin, 174, 112727.

[67] Hanen, R., Moualhi, Y., & Rahmouni, H. (2026). Pr 0.7 Ca 0.3 Mn 0.8 Cr 0.2 O 3 as a promising candidate for sensor and thermistor applications: investigation of TCR, SF, β, and α parameters. Materials Advances.

[68] Batista, F. Q., Lopes, D. J., Dura, O. J., Mikhalev, S. M., Constantinescudd, G., Costa, F. M., ... & Ferreira, N. M. (2025). Laser processing of calcium manganite-based materials for thermoelectric generators. Ceramics International, 51(30), 62231-62242.

[69] Gouda, G. M., & Nagendra, C. L. (2013). Preparation and characterization of thin film thermistors of metal oxides of manganese and vanadium (Mn-VO). Sensors and Actuators A: Physical, 190, 181-190.

[70] Gao, Y. Q., Huang, Z. M., Hou, Y., Wu, J., Zhou, W., OuYang, C., ... & Chu, J. H. (2014). Structural and electrical properties of Mn1. 56Co0. 96Ni0. 48O4 NTC thermistor films. Materials Science and Engineering: B, 185, 74-78.